\documentclass[aps,preprint]{revtex4-2}
\usepackage{amsmath,amssymb}
\usepackage{graphicx}
\usepackage{bm}
\usepackage{slashed}
\usepackage{xcolor}
\usepackage{tikz}
\usepackage{hyperref}
  \usetikzlibrary{arrows.meta,decorations.pathmorphing}

\begin{document}

\title{
Vector–axial response and chirality-selective screening in Weyl superconductors}
\author{Mehran Z. Abyaneh}
\email{me\_zahiri@sbu.ac.ir}
\affiliation{
Department of Physics, Shahid Beheshti University, G.C., 
Evin, Tehran 19839, Iran
}

\date{\today}
\begin{abstract}
The emergent axial symmetry of Weyl semimetals
provides a natural setting for multicomponent
superconductivity in which intra-node pairing
condensates carry equal electromagnetic charges
and opposite axial charges. We investigate the
collective excitation spectrum, thermodynamic
stability, and electromagnetic response of
competing intra-node finite-momentum pairing
condensates. A microscopic Dirac--Nambu interaction
model identifies the common and relative amplitude
and phase fluctuation channels. Within an extended
phenomenological Ginzburg--Landau theory,
inter-condensate repulsion drives relative Higgs
softening at finite superconducting amplitudes,
while higher-order interactions stabilize an
intermediate chirality-asymmetric superconducting
phase. An externally maintained axial condensate
counterflow enables linear electromagnetic excitation
of the relative Higgs mode even in the
chirality-symmetric phase and in the absence of
a net background electromagnetic current, producing
a polarization-dependent optical resonance and
suppressing the electromagnetic stiffness along
the spatial direction of the counterflow.
At fixed axial condensate momentum, we establish
a sufficient global stability condition for a
continuous transition at which the parallel
electromagnetic stiffness vanishes while the
perpendicular stiffness, both condensate amplitudes,
and the fixed-momentum relative Higgs gap remain
finite. For repulsive inter-condensate coupling,
this critical point is not preempted by a local
longitudinal axial momentum redistribution
instability. The associated soft coupled mode
retains a finite magnetic weight under the
specified boundary conditions, leading to a
direction-dependent divergence of the integrated
linear-response magnetic penetration depth.
These results establish a nonanomalous mechanism
for anisotropic Meissner screening in Weyl
superconductors.
\end{abstract}

\maketitle
\section{Introduction}

Multicomponent superconductors provide a natural setting for investigating
competing pairing instabilities and unconventional collective excitations.
In addition to the conventional Higgs mode, they support relative amplitude
and phase fluctuations whose properties depend on inter-condensate
interactions \cite{Murotani2017,Pekker2015,Shimano2020}.
The coupling of condensate fluctuations to electromagnetic fields is rooted
in the Anderson--Higgs mechanism
\cite{Anderson1,Anderson2,Anderson1963,Higgs,Weinberg1996}.

Weyl semimetals (WSMs) host chiral quasiparticles
associated with topologically protected band-touching
points that act as monopoles of Berry curvature,
giving rise to unconventional transport phenomena,
including those associated with the chiral
anomaly~\cite{ZyuzinBurkov2012,Burkov2,Xu2015,Ilan,Son2013}.
In a lattice system, Weyl nodes occur with
vanishing total chirality~\cite{Nielsen1983}.
The minimal realization therefore consists of
two Weyl nodes of opposite chirality.
In the absence of chirality-changing processes,
the low-energy theory admits an emergent global
$U(1)_V\times U(1)_A$ symmetry associated with
the conservation of total and relative node
charges~\cite{Bednik2016}.
While the vector symmetry is associated with
electric charge conservation, the axial symmetry
is an approximate low-energy symmetry whose
validity depends on the suppression of inter-node
scattering and other chirality-changing processes.

The existence of chirality-resolved electronic
degrees of freedom provides a natural setting
for multicomponent superconductivity in Weyl
materials. The node index plays a role analogous
to the valley degree of freedom in multivalley
systems~\cite{valley_review}.
In time-reversal-breaking Weyl superconductors,
uniform inter-node Bardeen--Cooper--Schrieffer
(BCS) pairing competes with finite-momentum
intra-node Fulde--Ferrell--Larkin--Ovchinnikov
(FFLO) pairing
\cite{BCS,FFLO,LO,Meng2012,Cho2012,Bednik2015,Wei,Fang2023}.
Whereas inter-node pairing is axially neutral,
intra-node pairing supports two superconducting
condensates carrying equal electromagnetic
charges and opposite axial charges.
When both condensates are present, their common
and relative phases are associated with the
breaking of the vector and emergent axial
symmetries, respectively.

This charge structure distinguishes Weyl
superconductors as a physically motivated
platform for investigating relative condensate
dynamics. In particular, perturbations that
couple oppositely to the two Weyl nodes, such
as strain-induced axial gauge fields
\cite{Cortijo2015,pikulin2016}, provide a
potential means of addressing the relative
condensate sector independently of the common
electromagnetic sector.
Although relative amplitude fluctuations and
their coupling to electromagnetic fields are
not exclusive to Weyl superconductors~\cite{Murotani2017,Moor2017,Nakamura2019}, the
chirality-resolved pairing structure provides
a natural physical origin for the axial
counterflow and its coupling to the relative
Higgs mode investigated in this work.

Axial and anomaly-related responses in Weyl
materials~\cite{Son2013,Ilan,Bednik2016}
and axion electrodynamics in topological and
Weyl superconductors
\cite{Qi2013,Shyta2024,ShytaPRB2025,Abyaneh20252}
provide context for the distinct, nonanomalous
mechanism studied here.
Throughout this work, the axial field is treated
as an external effective source rather than an
independent dynamical gauge field.

Using a Dirac--Nambu formulation of Bogoliubov--de Gennes (BdG) theory
\cite{Gennes,Bogoliubov1,Abyaneh20252}, we classify the common and
relative amplitude and phase fluctuations of the intra-node paired state.
The effective short-range interaction is formulated using the Nambu--Jona-Lasinio (NJL) construction \cite{NJL1961a,NJL1961b,Hatsuda1994}. We subsequently adopt a phenomenological extended Ginzburg--Landau (GL) potential to investigate inter-condensate competition, relative Higgs softening and continuous chirality selection.

Although superconducting Higgs modes generally couple weakly to
linear electromagnetic probes \cite{Pekker2015,Matsunaga2014,Shimano2020},
a background supercurrent can enable linear optical excitation of the
conventional Higgs mode \cite{Moor2017,Nakamura2019}.
Optical conductivity has also been investigated as a probe of pairing
in Weyl superconductors \cite{Fang2024}. Here, a maintained relative
condensate counterflow enables linear electromagnetic excitation of the
relative Higgs mode, producing a polarization-dependent optical resonance
even without equilibrium chirality imbalance.

Collective condensate fluctuations can modify magnetic
penetration lengths in multicomponent superconductors
\cite{Silaev2018,Speight2019}.
Unlike the mixed magnetic and condensate decay modes
previously investigated in anisotropic multicomponent
superconductors, the mixing considered here is induced
by a maintained axial counterflow.
The relative Higgs susceptibility reduces the
electromagnetic stiffness along the counterflow.
Within the homogeneous quartic approximation,
the vanishing of this stiffness is preempted by a
first-order transition. An eighth-order GL interaction
can remove this preemption, allowing a continuous
transition at which one inverse magnetic penetration
length vanishes while the perpendicular electromagnetic
stiffness and both condensate amplitudes remain finite.
This mechanism is distinct from chirality-selective
quasiparticle gapping in flux-biased Weyl superconductors
\cite{OBrien2017} and from the rank deficiency of
the combined vector--axial stiffness in the
single-chirality limit, which is also discussed
in this work.

Our results identify polarization-resolved optical spectroscopy and
anisotropic Meissner screening as complementary probes of relative
Higgs criticality and competing superconducting condensates in Weyl materials.

\section{
Microscopic model of Weyl superconductivity}
\label{chirality_nambu}
\subsection{Electronic structure and superconducting pairing}
The Weyl Hamiltonian around the nodes located at $\pm \mbox{\boldmath$q$}$ takes the form (in units in which
$\hbar=v_F=1$)
\begin{equation}\label{WeylH}
{\cal H}_{\rm W}(\mbox{\boldmath$p$} )=\left( \begin{array}{cc}
H^{\rm W}_{+} & \mathbf{0}_{2\times 2} \\
\mathbf{0}_{2\times 2} \  & H^{\rm W}_{-}\\
\end{array} \right)
\qquad\text{with}\qquad
H^{\rm W}_{\pm}= \pm
\mbox{\boldmath$\sigma$}\cdot\left(\mbox{\boldmath$p$}
\mp\mbox{\boldmath$q$}\right),
\end{equation}
where $\sigma_{i}$, with $i=1,2,3$, are the $2\times2$ Pauli matrices in the spin space,  $ \mbox{\boldmath$p$} $ is the quasiparticle momentum, the signs $ \pm $ refer to the two chiralities and $\mathbf{0}_{2\times 2}$ is a $2\times2$ zero matrix.
The axial momentum shift can be removed locally
from the kinetic term by a position-dependent
axial transformation. In the presence of external
electromagnetic fields, the anomalous Jacobian
of this transformation generates axion-like
contributions to the effective action, providing
a framework for anomalous electromagnetic
responses in Weyl semimetals~\cite{ZyuzinBurkov2012,Burkov2}.

Superconductivity has been observed in the Weyl
semimetal candidate MoTe$_2$~\cite{Qi2016},
whose type-II Weyl electronic structure has been
investigated experimentally~\cite{Jiang2017}.
 The BdG Hamiltonian can be written in the form
\begin{equation}\label{BdGH}
\mathcal{H}_{\rm BdG}(\mathbf{p}) =
\begin{pmatrix}
\mathcal{H}_{\rm W}(\mathbf{p}) - \boldsymbol{\mu} & {\Delta}\\
{\Delta}^\dagger & \boldsymbol{\mu} - \mathcal{C}^{-1} \mathcal{H}_{\rm W}(\mathbf{p}) \mathcal{C}
\end{pmatrix}, 
\end{equation}
where $\mu$ is the chemical potential and $\mathcal{C}=i\gamma_2\mathsf K$ is the charge-conjugation operator, with $\mathsf K$ denoting complex conjugation. The pairing matrix $\Delta$ couples the particle
and hole sectors of the BdG Hamiltonian and is generated dynamically through spontaneous symmetry breaking.
 Throughout this section, we consider the
linearized isotropic Weyl theory at the neutrality
point, $\mu=0$.

The BCS and FFLO pairing sectors have been
investigated in various microscopic formulations,
see, e.g., Refs.~\cite{Cho2012,Bednik2015,Sinha2020}.
For the present analysis, it is convenient to
accommodate both inter-node (BCS) pairing and
intra-node finite-momentum (FFLO) pairing within
a common Dirac--Nambu representation.
The BdG Hamiltonian takes the form
\begin{equation}
\mathcal{H}_{\rm BdG}=
\begin{pmatrix}
-\tau_3\boldsymbol{\sigma}\cdot\mathbf p
-\tau_0\boldsymbol{\sigma}\cdot\mathbf q
& \hat{\Delta}\\
\hat{\Delta}^{\dagger}
&-\tau_3\boldsymbol{\sigma}\cdot\mathbf p
-\tau_0\boldsymbol{\sigma}\cdot\mathbf q
\end{pmatrix},
\label{BCS/FFLO}
\end{equation}
acting in the Nambu basis 
\begin{align}\label{nambu}
\Psi =(\Phi_-,\Phi_+,\Phi_+^c,-\Phi_-^c)^T,
\end{align}
 with
$\Phi_\pm=(\phi_{\uparrow\pm},\phi_{\downarrow\pm})^T$
and
$\Phi_\pm^c=(\phi^*_{\downarrow\pm},
-\phi^*_{\uparrow\pm})^T$.
In Eq.~(\ref{BCS/FFLO}), the finite node displacement
is encoded in the axial momentum shift.
In the following FFLO analysis, we work in
node-centered momentum coordinates, in which
the kinetic axial shift is removed and the
intra-node pairing amplitudes are spatially uniform.

For our purposes, it is convenient to express the
BdG theory in a compact covariant form in which
the vector and axial symmetries are manifest.
To this end, we introduce the Clifford generators
\begin{equation}
\Gamma^0=\rho_1\tau_1 \sigma_0,\qquad
\Gamma^i=i\rho_1\tau_2\sigma_i,\qquad
\Gamma^5\equiv i\Gamma^0\Gamma^1\Gamma^2\Gamma^3
=-\rho_0\tau_3\sigma_0,
\end{equation}
where $\rho_i$ and $\tau_i$ are Pauli matrices acting in
particle-hole and chirality space, respectively. 
These matrices satisfy
$\{\Gamma^\mu,\Gamma^\nu\}
=2\eta^{\mu\nu}I_8$ and
$\{\Gamma^\mu,\Gamma^5\}=0$,
where $\eta^{\mu\nu}=\mathrm{diag}(1,-1,-1,-1)$
is the Minkowski metric and $I_8$ is the
$8\times8$ identity matrix.

The BdG Lagrangian can then be expressed as
\cite{Abyaneh20252}
\begin{equation}\label{covLag}
\mathcal{L}
=\frac12\overline{\Psi}
\left[
\Gamma_\mu(p^\mu-q^\mu\Gamma^5)
-\mathcal{M}
\right]\Psi,
\end{equation}
where $\overline{\Psi}
=\Psi^\dagger\Gamma^0$,
and the factor $1/2$ accounts for Nambu redundancy.
The axial shift enters through a $\Gamma^5$-type
coupling, providing a natural framework for the
vector--axial response analysis developed below.
It should be mentioned that the Clifford algebra does not imply spacetime Lorentz symmetry of the underlying crystal~\cite{Abyaneh20252}.

\subsection{Canonical symmetries of the neutral BdG Hamiltonian}
\label{app:canonical_symmetry}
To examine the internal canonical symmetries of the
pairing sectors, we first consider the neutral,
shift-free kinetic Hamiltonian $H_0=\Gamma^0\boldsymbol{\Gamma}\cdot\mathbf p
=-\rho_0\tau_3\boldsymbol{\sigma}\cdot\mathbf p$. 
The canonical generators,
which commute with $H_0$, are $\Gamma^5$ and
\begin{equation}
\Sigma_1=\rho_1\tau_3\sigma_0,\qquad
\Sigma_2=\rho_2\tau_3\sigma_0,\qquad
\Sigma_3=\rho_3\tau_0\sigma_0,
\label{Sigma_generators}
\end{equation}
which satisfy
\begin{equation}
[\Sigma_i,\Sigma_j]=2i\epsilon_{ijk}\Sigma_k,
\qquad [\Gamma^5,\Sigma_i]=0,\qquad\textit{and}\qquad
[H_0,\Sigma_i]=0
\end{equation}
and constitute a canonical $SU(2)_V$ symmetry.

With these definitions, the inter-node BCS
and symmetric intra-node FFLO pairing Hamiltonians
take the respective forms
\begin{equation}
H_{\rm B}=H_0+\Delta_{\rm B}\Sigma_1,
\qquad
H_{\rm F}=H_0+\Delta_{\rm F}\Gamma^0,
\end{equation}
where the pairing amplitudes are chosen real. The corresponding spectra are
\begin{equation}
\begin{aligned}
E_{\rm B}&=\pm(|\mathbf p|\pm\Delta_{\rm B}),\qquad\textit{and}\qquad
E_{\rm F}&=\pm\sqrt{\mathbf p^2+\Delta_{\rm F}^2}.
\end{aligned}
\end{equation}
Thus, within the present isotropic singlet model,
only FFLO pairing constitutes a fully gapped quasiparticle spectrum. The distinction between the BCS and FFLO states
is consistent with previous studies of superconducting
Weyl semimetals, which distinguish nodal inter-node
pairing from fully gapped intra-node
pairing~\cite{Cho2012,Bednik2015}. Fang et al.~\cite{Fang2023} investigated hybrid BCS–FFLO pairing and found that it was not the ground state within their microscopic model.

In the Nambu basis~(\ref{nambu}), the
common and opposite phase rotations of the
electronic Weyl fields,
$\Phi_\pm\to e^{i\varphi}\Phi_\pm$ and
$\Phi_\pm\to e^{\pm i\theta}\Phi_\pm$,
are represented by
$\Psi\to e^{i\varphi\Sigma_3}\Psi$ and
$\Psi\to e^{i\theta\Gamma^5}\Psi$, respectively.
Hence, $\Sigma_3$ and $\Gamma^5$ are identified
as the generators of the physical vector
$U(1)_V$ and axial $U(1)_A$ transformations.
Since both generators commute with $H_0$,
these transformations are symmetries of the
neutral kinetic Hamiltonian.
The physical vector symmetry $U(1)_V$ is
therefore a subgroup of the canonical $SU(2)_V$ symmetry and the neutral kinetic theory possesses
an enlarged canonical symmetry
\begin{equation}
U(1)_A\times SU(2)_V.
\end{equation}
The eigenvalues of the relevant charge and chirality
operators are summarized in
Table~\ref{chirality_eigenvalues}.

For the BCS and FFLO condensates, the corresponding
canonical symmetry reductions are
\begin{equation}
\begin{aligned}
U(1)_A\times SU(2)_V
&\xrightarrow{\Delta_{\rm B}}
U(1)_A\times U(1)_{\Sigma_1},\\
U(1)_A\times SU(2)_V
&\xrightarrow{\Delta_{\rm F}}
U(1)_{\Sigma_2},
\end{aligned}
\label{FFLO_pattern}
\end{equation}
up to discrete group identifications.
In particular, for the FFLO state
\begin{equation}
\begin{aligned}
[\Gamma^5,H_{\rm F}]=2\Delta_{\rm F}\Gamma^5\Gamma^0,\quad
[\Sigma_1,H_{\rm F}]=2\Delta_{\rm F}\Sigma_1\Gamma^0,\quad
[\Sigma_2,H_{\rm F}]=0,\quad
[\Sigma_3,H_{\rm F}]=2\Delta_{\rm F}\Sigma_3\Gamma^0.
\end{aligned}
\label{FFLO_breaking}
\end{equation}

The enlarged symmetry is a property of the neutral linearized kinetic theory and need not be respected by microscopic interactions, electromagnetic couplings, or the physical node-momentum assignments.
As discussed in Appendix~\ref{app:pairing_structure} the Inter-node BCS pairing is axially neutral and breaks only the vector phase symmetry, $U(1)_V$, whereas
intra-node FFLO pairing breaks both $U(1)_V$
and $U(1)_A$ in the axial-symmetric limit when
both chirality-resolved condensates are present.
Consequently, the FFLO state supports an
additional relative phase mode~\cite{Abyaneh20252},
associated with axial symmetry breaking and a
finite axial stiffness.  
Furthermore, as the axial momentum-shift term
$-\rho_0\tau_0\boldsymbol{\sigma}\cdot\mathbf q$
commutes with $\Gamma^5$ and $\Sigma_i$, the canonical symmetry analysis remains
unchanged in the presence of the finite node
displacement $\mathbf q$, for the stated pairing matrices.

In what follows, we restrict our analysis to the FFLO state and retain only the physical vector and axial phase symmetries.
Inter-node processes that explicitly break
$U(1)_A$ may generate relative phase locking
and modify the low-energy collective dynamics.
In the following microscopic analysis, such
explicit symmetry-breaking terms are neglected.
\subsection{Collective amplitude and phase excitations}
\label{NJL_collective_modes}

To investigate the collective excitation spectrum
of the intra-node paired state, we introduce an
effective short-range electronic interaction that
preserves the common and relative phase symmetries
of the two superconducting condensates.
The interaction is conveniently expressed in
the Dirac--Nambu representation using the NJL construction
\cite{NJL1961a,NJL1961b,Hatsuda1994,Abyaneh20252}.
The eight-dimensional representation admits the
conserved physical chirality operator
\begin{equation}
\chi=\Sigma_3\Gamma^5,\qquad
[\chi,\Gamma^\mu]=0,\qquad
\chi^2=I_8.
\end{equation}
While $\Gamma^5$ distinguishes the Lorentz chirality of the Nambu components, $\chi$ identifies their original Weyl node, assigning the same eigenvalue to a Weyl field and its charge conjugate. The projectors $P^\chi_\pm=(I_8\pm\chi)/2$ therefore resolve the two independent intra-node FFLO pairing sectors. Also, the projectors 
$P^5_\pm=(I_8\pm\Gamma^5)/2$, resolve the positive and negative axial-charge sectors, which are also the Lorentz-chirality sectors of your Dirac–Nambu representation. Interestingly, these projectors resolve the inter-node BCS pairing sectors, since BCS pairing couples \(\Phi_+\) to \(\Phi_-^c\) and \(\Phi_-\) to \(\Phi_+^c\).

\begin{table}[t]
\centering
\caption{Eigenvalues of the Nambu, axial and
physical chirality operators.}
\label{chirality_eigenvalues}
\setlength{\tabcolsep}{12pt}
\renewcommand{\arraystretch}{1.2}
\begin{tabular}{lccc}
\hline\hline
Component & $\Sigma_3$ & $\Gamma^5$ & $\chi$\\
\hline
$\Phi_-$    & $+1$ & $-1$ & $-1$\\
$\Phi_+$    & $+1$ & $+1$ & $+1$\\
$\Phi_+^c$  & $-1$ & $-1$ & $+1$\\
$-\Phi_-^c$ & $-1$ & $+1$ & $-1$\\
\hline\hline
\end{tabular}
\end{table}

We consider the following effective electronic interaction model
\begin{equation}
\begin{aligned}
\mathcal L_{\rm NJL}^{\rm F}
=&\frac12\bar\Psi
i\Gamma^\mu\partial_\mu\Psi+\frac{G}{8}
(S^2+S_\chi^2+P_V^2+P_A^2),
\end{aligned}
\label{NJL_explicit_Lagrangian}
\end{equation}
where $G>0$ and
\begin{equation}
\begin{aligned}
S&=\bar\Psi\Psi,&
S_\chi&=\bar\Psi\chi\Psi,\\
P_V&=i\bar\Psi\Sigma_3\Psi,&
P_A&=i\bar\Psi\Gamma^5\Psi.
\end{aligned}
\label{NJL_collective_bilinears}
\end{equation}
Here, $S$ and $S_\chi$ denote the amplitude-channel bilinears,
while $P_V$ and $P_A$ denote the bilinears associated
with the common and relative phase channels, respectively.

The interaction is invariant under the vector
and axial transformations
\begin{equation}
\Psi\longrightarrow
e^{i(\varphi\Sigma_3+\theta\Gamma^5)}\Psi,
\end{equation}
where the vector transformation mixes the pairs
$(S,P_V)$ and $(S_\chi,P_A)$, while the
axial transformation mixes $(S,P_A)$ and
$(S_\chi,P_V)$, leaving the sum of their
squares invariant. At the symmetric FFLO saddle point, the
fermionic propagator is
\begin{equation}
S_{\rm F}(p)=
\frac{\Gamma^\mu p_\mu+\Delta_{\rm F}}
{p^2-\Delta_{\rm F}^2+i\epsilon}.
\label{NJL_fermionic_propagator}
\end{equation}
  The collective excitations are determined by
the polarization functions
\begin{equation}
\Pi_Y(Q)=-\frac{i}{2}\int^\Lambda
\frac{d^4p}{(2\pi)^4}
\operatorname{Tr}\left[
Y iS_{\rm F}(p+Q)Y iS_{\rm F}(p)
\right],
\label{NJL_polarization_general}
\end{equation}
where
$p=(p^0,\mathbf p)$ is the internal fermionic
four-momentum, and $Q=(\omega,\mathbf Q)$
is the external collective-mode four-momentum and the factor $1/2$ accounts for Nambu
redundancy. From the bilinear definitions in Eq.~(\ref{NJL_collective_bilinears}), the corresponding fermionic vertices are identified as
\begin{equation}
Y_h=I_8,\quad Y_X=\chi,\quad
Y_{\pi_V}=i\Sigma_3,\quad Y_{\pi_A}=i\Gamma^5,
\end{equation}
where the indices $h$ and $X$ describe the common and relative amplitude fluctuations, respectively, while $\pi_V$ and $\pi_A$ denote the amplitude-normalized common and relative phase fluctuations.
Since $\bar\Psi=\Psi^\dagger\Gamma^0$, the corresponding vertices in the BdG Hamiltonian representation are obtained as $V_Y=\Gamma^0Y$, such that $\bar\Psi Y\Psi=\Psi^\dagger V_Y\Psi$. The four collective fluctuation channels and their corresponding NJL and BdG vertices are summarized in Table~\ref{tab:collective_modes}.
Within the Gaussian (random-phase) approximation,
the corresponding collective-mode conditions are
\begin{equation}
1-G\Pi_Y(Q)=0.
\end{equation}

The distinction between the amplitude and phase channels follows from the algebraic properties of their fermionic vertices. The amplitude vertices satisfy
$[Y_h,\Gamma^\mu]=[Y_X,\Gamma^\mu]=0$, whereas the phase vertices satisfy $\{Y_{\pi_V},\Gamma^\mu\}=\{Y_{\pi_A},\Gamma^\mu\}=0$. In the BdG Hamiltonian representation, all four vertices anticommute with the kinetic Hamiltonian $H_0$, while the amplitude vertices commute with the equilibrium FFLO pairing matrix $\Delta_{\rm F}\Gamma^0$ and the phase vertices anticommute with it. Furthermore, the relations $Y_X=\chi Y_h, Y_{\pi_A}=\chi Y_{\pi_V}$ together with $[\chi,S_{\rm F}(p)]=0$ and $\chi^2=I_8$, imply that the two amplitude-channel polarization functions coincide and that the two phase-channel polarization functions are identical. Evaluation of the traces at vanishing external spatial momentum gives
\begin{equation}
\begin{aligned}
\Pi_h(Q)=\Pi_X(Q)
&=\Pi_{\pi_A}(0)+(4\Delta_{\rm F}^2-Q^2)\mathcal J(Q),\\
\Pi_{\pi_V}(Q)=\Pi_{\pi_A}(Q)
&=\Pi_{\pi_A}(0)-Q^2\mathcal J(Q),
\end{aligned}
\label{NJL_collective_polarizations}
\end{equation}
where
\begin{equation}
\Pi_{\pi_A}(0)=4i\int^\Lambda\frac{d^4p}{(2\pi)^4}
\frac{1}{p^2-\Delta_{\rm F}^2+i\epsilon}
\end{equation}
and
\begin{equation}
\mathcal J(Q)=2i\int^\Lambda\frac{d^4p}{(2\pi)^4}
\frac{1}{
[(p+Q)^2-\Delta_{\rm F}^2+i\epsilon]
[p^2-\Delta_{\rm F}^2+i\epsilon]}.
\end{equation}

At zero temperature, the gap equation reads
\begin{equation}
1=G\Pi_{\pi_A}(0)
=\frac{G}{\pi^2}\int_0^\Lambda
\frac{p^2\,dp}{\sqrt{p^2+\Delta_{\rm F}^2}},
\label{NJL_gap_equation}
\end{equation}
yielding the critical coupling
$G_c=2\pi^2/\Lambda^2$.
The momentum cutoff $\Lambda$ represents the
ultraviolet scale beyond which the linearized
Weyl dispersion and the effective short-range
interaction are no longer applicable.
The model is therefore understood as a low-energy
description of the electronic states near the
Weyl nodes rather than a microscopic lattice
Hamiltonian.
At charge neutrality, the vanishing normal-state
density of states leads to a finite critical
pairing interaction $G_c$.
Consequently
\begin{equation}
\begin{aligned}
1-G\Pi_{h,X}(Q)
&=G(Q^2-4\Delta_{\rm F}^2)\mathcal J(Q),\\
1-G\Pi_{{\pi_V},\pi_A}(Q)
&=GQ^2\mathcal J(Q).
\end{aligned}
\end{equation}
The minimal NJL model therefore yields two
degenerate amplitude channels at the
two-quasiparticle threshold and two gapless phase channels. Denoting the collective-mode energies at vanishing
external spatial momentum by $\Omega_Y$ we get 
\begin{equation}
\Omega_h=\Omega_X=2\Delta_{\rm F},
\qquad
\Omega_{\pi_V}=\Omega_{\pi_A}=0.
\label{NJL_collective_masses}
\end{equation}
 The amplitude-channel solutions occur at the
continuum threshold and need not correspond
to isolated poles.

\begin{table*}[t]
\centering
\caption{Collective fluctuation channels of the
chirality-resolved FFLO condensates in the
minimal NJL model.}
\label{tab:collective_modes}
\begin{tabular}{lllc}
\hline\hline
Collective channel & NJL vertex $Y$\,\,\,\,
& BdG vertex $V_Y$ &\,\, $\Omega(\mathbf Q=0)$\\
\hline
Common amplitude $h$\,\,\,\,
& $I_8$ & $\rho_1\tau_1$ & $2\Delta_{\rm F}$\\
Relative amplitude $X$
& $\chi$ & $\rho_2\tau_2$ & $2\Delta_{\rm F}$\\
Common phase $\pi_V$
& $i\Sigma_3$ & $\rho_2\tau_1$ & $0$\\
Relative phase $\pi_A$
& $i\Gamma^5$ & $-\rho_1\tau_2$ & $0$\\
\hline\hline
\end{tabular}
\end{table*}
The two phase channels in Table~\ref{tab:collective_modes} provide the microscopic basis
for the vector--axial London response~\cite{London1935}
developed below.

\section{Electromagnetic response of chirality-resolved condensates}

In this section we consider the condensate response to vector
and axial fields. The electromagnetic $U(1)_V$
symmetry is gauged, whereas $A_\mu^5$ is treated
as an external axial source with no independent
Maxwell term. The resulting vector--axial London
response is therefore characterized by a condensate
stiffness matrix, rather than a mass matrix for
two dynamical gauge fields.

In the FFLO representation of the preceding section, the source-coupled derivative is
\begin{equation}
D_\mu=\partial_\mu-ie\Sigma_3 A_\mu-ig\Gamma^5 A^5_\mu,
\end{equation}
which transforms covariantly under $\Psi\to e^{i\Sigma_3\varphi+i\Gamma^5\theta}\Psi$ if $A_\mu\to A_\mu+\partial_\mu\varphi/e$ and $A^5_\mu\to A^5_\mu+\partial_\mu\theta/g$. The latter is a formal source transformation
rather than an independent dynamical gauge
redundancy. The axial symmetry may, moreover,
be explicitly broken or anomalous in the
underlying microscopic theory.

The two FFLO pairing sectors are selected by
the physical chirality projectors $P^\chi_\pm$
introduced in Sec.~\ref{NJL_collective_modes}.
We denote their complex order parameters by
$\eta_{1_{\rm F}}$ (negative chirality) and
$\eta_{2_{\rm F}}$ (positive chirality), and the
inter-node BCS order parameter by $\eta_{\rm B}$.
Their transformation laws are
(see Appendix~\ref{app:pairing_structure})
\begin{equation}\label{identifying}
\begin{aligned}
\eta_{\rm B}&\to e^{2i\varphi}\eta_{\rm B},\\
\eta_{1_{\rm F}}&\to e^{2i(\varphi-\theta)}\eta_{1_{\rm F}},\\
\eta_{2_{\rm F}}&\to e^{2i(\varphi+\theta)}\eta_{2_{\rm F}}.
\end{aligned}
\end{equation}
The resulting charge assignments are summarized in Table~\ref{chargetable}.
\begin{table}[h]
\centering
\caption{Vector and effective axial charges of the Weyl fields and superconducting condensates.}
\label{chargetable}
\begin{tabular}{c|ccccc}
 & $\Phi_-$ & $\Phi_+$ & $\eta_{1_{\rm F}}$ & $\eta_{2_{\rm F}}$ & $\eta_{\rm B}$ \\ \hline
$q_V$ & 1 & 1 & 2 & 2 & 2 \\
$q_A$ & -1 & 1 & -2 & 2 & 0
\end{tabular}
\end{table}

\subsection{London response of inter-node pairing}

We first consider the BCS sector, described by the effective condensate Lagrangian
\begin{equation}
\mathcal{L}_B = (D_\mu \eta_{\rm B})^\dagger (D^\mu \eta_{\rm B}) - V_{\rm B},
\end{equation}
where $V_{\rm B}$ denotes the condensate potential.
At this stage, the equilibrium condensate amplitudes
are treated as phenomenological inputs, and the
gradient terms are assumed to have canonical
normalization. Since $\eta_{\rm B}$ carries vector charge, as can be seen in Table~\ref{chargetable} and is neutral under $U(1)_A$, its covariant derivative reads
\begin{equation}
D_\mu \eta_{\rm B} = (\partial_\mu - 2ie A_\mu)\eta_{\rm B}.
\end{equation}
When the superconducting order parameter acquires
a nonzero equilibrium amplitude
$\langle \eta_{\rm B} \rangle = v/\sqrt{2}$,
the kinetic term generates a screening scale
for the electromagnetic field
\begin{equation}
\mathcal{L}_{\rm scale} = 2 e^2 v^2 A_\mu A^\mu,
\end{equation}
corresponding to an electromagnetic screening scale $m_B^2 = 4 e^2 v^2$. With the convention $\mathcal L_{\rm scale}=m_B^2 A_\mu A^\mu/2$, this describes the Anderson--Higgs mechanism and gives rise to the conventional Meissner effect~\cite{Meissner,Tinkham2004}.
Importantly, since $\eta_{\rm B}$ is neutral under $U(1)_A$, the BCS condensate generates no axial London stiffness and hence no claim about propagation of the external axial source follows.
\subsection{London response of intra-node pairing}\label{FFLOsec}

We now consider the FFLO sector, where both superconducting order parameters $\eta_{1_{\rm F}}$ and $\eta_{2_{\rm F}}$ carry charges under the vector and axial source structure. The effective condensate Lagrangian is
\begin{equation}\label{FFLOLag}
\mathcal{L}_F = |D_\mu \eta_{1_{\rm F}}|^2 + |D_\mu \eta_{2_{\rm F}}|^2 - V_{\rm F}
\end{equation}
and from Table~\ref{chargetable} the covariant derivatives take the form
\begin{align}\label{covanderiv}
D_\mu \eta_{1_{\rm F}} &= (\partial_\mu - 2ie A_\mu + 2ig A^5_\mu)\eta_{1_{\rm F}}, \\ \nonumber
D_\mu \eta_{2_{\rm F}} &= (\partial_\mu - 2ie A_\mu - 2ig A^5_\mu)\eta_{2_{\rm F}}.
\end{align}
The two intra-node superconducting condensates
are parametrized by the equilibrium order parameters
$\langle \eta_{1\rm{F}} \rangle =
v_1 e^{i\theta_1}/\sqrt{2}$ and
$\langle \eta_{2\rm{F}} \rangle =
v_2 e^{i\theta_2}/\sqrt{2}$.
For static transverse sources and uniform phases, the London-limit response is determined
by the condensate amplitudes. In the $(A_\mu,A_\mu^5)$ basis, the resulting
vector--axial superfluid-stiffness matrix is
\begin{equation}\label{massmatrix0}
m_F^2 =
4\begin{pmatrix}
e^2(v_1^2+v_2^2) & eg(v_2^2-v_1^2)\\
eg(v_2^2-v_1^2) & g^2(v_1^2+v_2^2)
\end{pmatrix},
\end{equation}
where the off-diagonal term shows that chirality-asymmetric
condensation, $v_1\neq v_2$, mixes the vector and
axial response channels. 

The eigenvalues of $m_F^2$
determine the stiffnesses of the corresponding
response eigenchannels. For $v_1=v_2$, the vector--axial mixing vanishes and the eigenmodes
align with the original fields, $Z_{1\mu}=A_\mu$ and
$Z_{2\mu}=A_\mu^5$. The electromagnetic sector then acquires the
conventional screening scale, while the axial response channel acquires a
finite stiffness~\cite{Abyaneh20251}.
A particularly important regime is the strongly asymmetric limit
$v_2\gg v_1$, with $v_1/v_2\rightarrow0$, corresponding to a
single-chirality condensate. In this limit,
$
m_1^2=0,
m_2^2=4(e^2+g^2)v_2^2,
$
with stiffness eigenchannels
\begin{equation}\label{states}
Z_{1\mu} =
\frac{gA_\mu-eA_\mu^5}{\sqrt{e^2+g^2}},
\qquad
Z_{2\mu} =
\frac{eA_\mu+gA_\mu^5}{\sqrt{e^2+g^2}}.
\end{equation}

The physical meaning of these eigenchannels becomes
transparent from the static London free-energy density
in the single-chirality limit
\begin{equation}
\mathcal F_{\mathrm L}^{(v_1=0)}
=
2v_2^2(e\mathbf A+g\mathbf A^5)^2
=
2v_2^2(e^2+g^2)\mathbf Z_2^2.
\end{equation}
The determinant of the stiffness matrix
\begin{equation}
\det m_F^2=64e^2g^2v_1^2v_2^2,
\end{equation}
vanishes in the single-chirality limit and the null eigenchannel represents a combined
vector--axial perturbation that generates no
condensate restoring current.

To elucidate the chiral character of these eigenchannels,
consider their coupling to the fermion currents
\begin{equation}
\mathcal{L}_{\mathrm{int}}
=eA_\mu V_{\mathrm f}^\mu+gA_\mu^5A_{\mathrm f}^\mu,
\end{equation}
where
\begin{equation}
\begin{aligned}
V_{\mathrm f}^\mu=\frac12\bar\Psi\Gamma^\mu\rho_3\Psi
=\frac{R^\mu+L^\mu}{2}\qquad\textit{and}\qquad
A_{\mathrm f}^\mu=\frac12\bar\Psi\Gamma^\mu\Gamma^5\Psi
=\frac{R^\mu-L^\mu}{2}
\end{aligned}
\end{equation}
and
\begin{equation}
R^\mu=\bar\Psi\Gamma^\mu\rho_3P^\chi_+\Psi,
\qquad
L^\mu=\bar\Psi\Gamma^\mu\rho_3P^\chi_-\Psi,
\end{equation}
 are the chirality-resolved currents.
Substitution of Eq.~(\ref{states}) gives
\begin{equation}
\begin{aligned}
{\mathcal L}_{\rm int}=
Z_{1\mu}\frac{eg}{\sqrt{e^2+g^2}}L^\mu
+Z_{2\mu}
\left[
\frac{\sqrt{e^2+g^2}}{2}R^\mu
+\frac{e^2-g^2}{2\sqrt{e^2+g^2}}L^\mu
\right].
\end{aligned}
\end{equation}

 The null response eigenchannel $Z_{1\mu}$ couples
exclusively to the negative-chirality node current, whereas
$Z_{2\mu}$ generally couples to both chiral currents.
For $e=g$, the two eigenchannels become strictly
chirality selective, coupling exclusively to the
negative- and positive-chirality node currents, respectively.
The rank deficiency therefore identifies a
chirality-selective eigenchannel in the internal
vector--axial response space associated with the
unpaired Weyl sector, rather than a preferred
direction in real space.

\section{Competing condensates and electromagnetic response}
\label{sec:competing_condensates}

\subsection{Extended Ginzburg--Landau description}

Using the canonical normalization
of Eq.~\eqref{FFLOLag}, we denote the amplitudes
of the negative- and positive-chirality condensates
by $v_1$ and $v_2$, respectively.
The minimal NJL model introduced in
Sec.~\ref{NJL_collective_modes} yields degenerate
common and relative amplitude polarization
functions. To investigate the possible lifting
of this degeneracy, we introduce a phenomenological
extension of the minimal model.

Microscopic derivations of multicomponent GL theories
have established that the effective condensate
interactions and their coefficients depend on the
underlying electronic structure and microscopic
interaction matrix~\cite{Silaev2012,Orlova2013}.
Systematic extensions of conventional GL theory
have further demonstrated the importance of higher-order
contributions in describing the nonlinear interplay
between superconducting condensates~\cite{Vagov2012b}.
In the context of Weyl superconductivity, microscopic
investigations have emphasized the role of electronic
interactions in determining the competition between
inter-node and intra-node pairing configurations
\cite{Cho2012,Bednik2015,Fang2023}.
These considerations motivate the introduction of
mixed and higher-order condensate interactions,
whose coefficients are treated here as
phenomenological parameters.

To investigate the
competition between the two condensates, we
consider the extended GL potential
\begin{equation}
\begin{aligned}
V_{\rm F}(v_1,v_2)
={}&a(v_1^2+v_2^2)
+\frac{b}{2}(v_1^4+v_2^4)
+cv_1^2v_2^2+\lambda(v_2^2-v_1^2)^4,
\end{aligned}
\label{FFLO_effective_potential}
\end{equation}
where $a$ controls the onset of condensation,
$b$ is the self-interaction coefficient, and
$c$ describes the interaction between the two
condensates. We assume $b>0$, $c>-b$, and
$\lambda>0$.
The potential preserves the independent vector
and axial phase symmetries and the interchange
symmetry $v_1\leftrightarrow v_2$.

The quartic part of the potential has the
standard structure of Landau theories of
competing order parameters and multicomponent
superconductivity
\cite{Watanabe1985,Hecker2018,Hecker2023}.
Related bilinear combinations of superconducting
order parameters have been extensively investigated
in the context of secondary symmetry-breaking
instabilities and vestigial order
\cite{Hecker2018,Hecker2023}.
Here, we supplement the conventional quartic
potential with an eighth-order invariant that
provides nonlinear stabilization of the
condensate chirality imbalance and allows
for an intermediate chirality-asymmetric
superconducting phase.

The term $\lambda(v_2^2-v_1^2)^4$, although
eighth order in the condensate amplitudes, is
quartic in the chirality imbalance
$v_2^2-v_1^2$. Hence, it provides a minimal nonlinear stabilization
of the relative amplitude sector without
modifying its quadratic spectrum around the
chirality-symmetric configuration.
Other symmetry-allowed higher-order terms
are omitted to isolate this mechanism.

In terms of the variables
\begin{equation}
n=v_1^2+v_2^2,\qquad
d=v_2^2-v_1^2,
\qquad |d|\leq n,
\label{GL_density_imbalance}
\end{equation}
the potential becomes
\begin{equation}
V_{\rm F}(n,d)
=an+\frac{b+c}{4}n^2
+\frac{b-c}{4}d^2+\lambda d^4.
\label{GL_density_imbalance_potential}
\end{equation}
For $a<0$, minimization in the interior of
the physical domain gives
\begin{equation}
n_0=-\frac{2a}{b+c},\qquad
d_0(b-c+8\lambda d_0^2)=0.
\end{equation}
The symmetric configuration is therefore
characterized by
\begin{equation}
d_0=0,\qquad
v_1^2=v_2^2=v_0^2=-\frac{a}{b+c},
\label{GL_symmetric_solution}
\end{equation}
whereas for $c>b$ two asymmetric stationary
configurations emerge
\begin{equation}
d_0=\pm\sqrt{\frac{c-b}{8\lambda}},
\qquad
v_{1,2}^2=\frac{n_0\mp d_0}{2}.
\label{GL_asymmetric_solution}
\end{equation}
These configurations are related by chirality
interchange and remain energetically degenerate.
The asymmetric solution exists in the interior
of the physical domain provided $|d_0|<n_0$.

\subsection{Common and relative Higgs excitations}

In the symmetric phase, the equilibrium condensate
amplitudes satisfy $v_1=v_2=v_0$. To describe
independent amplitude fluctuations around this
configuration, we write $v_{1,2}=v_0+\delta v_{1,2}$
and define the common and relative amplitude
fluctuations as the symmetric and antisymmetric
combinations, respectively, $h_v=(\delta v_2+\delta v_1)/2$, $X_v=(\delta v_2-\delta v_1)/2$.
Inverting these relations yields
\begin{equation}
v_1=v_0+h_v-X_v,
\qquad
v_2=v_0+h_v+X_v.
\end{equation}
Thus, $h_v$ describes equal variations of the two
condensate amplitudes, whereas $X_v$ describes
opposite variations and therefore quantifies
fluctuations of the condensate chirality imbalance.
The chirality imbalance then becomes
\begin{equation}
d=4(v_0+h_v)X_v
\end{equation}
and consequently, the eighth-order contribution
takes the form
\begin{equation}
\lambda d^4
=256\lambda(v_0+h_v)^4X_v^4,
\end{equation}
which does not contribute to the quadratic
amplitude Lagrangian.

Expanding the FFLO condensate Lagrangian
around the symmetric configuration~\eqref{GL_symmetric_solution}
to quadratic order in the amplitude fluctuations,
in the absence of external fields and background
phase gradients, and introducing the canonically
normalized fields $H=\sqrt{2}h_v$ and $X=\sqrt{2}X_v$,
we obtain
\begin{equation}
\begin{aligned}
\mathcal L_{\rm amp}^{(2)}
={}&\frac12(\partial_\mu H)^2
+\frac12(\partial_\mu X)^2
-\frac12\Omega_h^2H^2
-\frac12\Omega_X^2X^2,
\end{aligned}
\label{quadratic_Higgs_Lagrangian}
\end{equation}
where
\begin{equation}
\begin{aligned}
\Omega_h^2&=4v_0^2(b+c)=-4a=4|a|,\\
\Omega_X^2&=4v_0^2(b-c)
=-4a\frac{b-c}{b+c}=4|a|\frac{b-c}{b+c}
\end{aligned}
\end{equation}
are the squared excitation energies of the common
and relative Higgs modes, respectively, at
vanishing spatial momentum $\mathbf Q=0$.

The two modes are degenerate in the absence
of the mixed quartic interaction ($c=0$).
For $0<c<b$, the relative Higgs excitation
lies below the common Higgs excitation, with
\begin{equation}
\frac{\Omega_X}{\Omega_h}
=\sqrt{\frac{b-c}{b+c}}.
\label{GL_Higgs_energy_ratio}
\end{equation}
Thus, increasing the inter-condensate
repulsion reduces the restoring force for
relative amplitude fluctuations without
softening the common amplitude mode.
 
The relative Higgs excitation becomes soft
at $c=b$ and
\begin{equation}
\lim_{c\to b^-}\Omega_X=0,\qquad
\lim_{c\to b^-}\Omega_h=2\sqrt{|a|}.
\end{equation}
But, importantly the equilibrium condensate
amplitudes remain finite
\begin{equation}
\lim_{c\to b^-}v_0^2=\frac{|a|}{2b}.
\label{GL_finite_condensate_softening}
\end{equation}
in this limit. 
The thermodynamic stability of the competing
condensate configurations is examined in
Appendix~\ref{Thermodynamic1}, where we demonstrate
that the relative Higgs softening marks the
continuous onset of spontaneous chirality imbalance.
  
\subsection{Physical realization of axial condensate counterflow}
\label{axial_counterflow}
To investigate the electromagnetic consequences of
relative Higgs softening, we introduce the common
and relative condensate phases
$\theta_{c,r}=(\theta_2\pm\theta_1)/2$ and the
gauge-invariant condensate momenta
\begin{equation}\label{genmoment}
P_\mu=A_\mu-\frac{\partial_\mu\theta_c}{2e},
\qquad
P_\mu^5=A_\mu^5-\frac{\partial_\mu\theta_r}{2g},
\end{equation}
whose spatial components are denoted by
$\mathbf P$ and $\mathbf P^5$, respectively.
We decompose the electromagnetic gauge field and
the condensate phases into their stationary background
values and fluctuations as
\begin{equation}
A_\mu=\overline A_\mu+\delta A_\mu,
\qquad
\theta_{c,r}=\overline{\theta}_{c,r}
+\delta\theta_{c,r}.
\end{equation}
The angular fluctuations $\delta\theta_c$ and
$\delta\theta_r$ describe the common and relative
phase fluctuations, respectively, and are related
to the amplitude-normalized phase fields introduced
in Sec.~\ref{NJL_collective_modes} through
\begin{equation}
\pi_V=\Delta_{\rm F}\delta\theta_c,
\qquad
\pi_A=\Delta_{\rm F}\delta\theta_r,
\end{equation}
to linear order around the real symmetric NJL saddle point.

In what follows, we consider a symmetric stationary
background with $\overline A_\mu=0$ and
\begin{equation}
\overline A_\mu^5=(0,\overline{\mathbf A}^{\,5}),
\qquad
\overline{\mathbf A}^{\,5}\neq0,
\end{equation}
where $\overline A_\mu^5$ denotes the background
axial source and $\overline{\mathbf A}^{\,5}$
its spatial component.
Under imposed phase boundary conditions, we take
$\partial_\mu\overline{\theta}_c=
\partial_\mu\overline{\theta}_r=0$, so that
\begin{equation}
\overline P_\mu=0,\qquad
\overline P_\mu^5=\overline A_\mu^5.
\end{equation}
Owing to the opposite axial charges of the two
chirality condensates, the prescribed spatial
axial momentum
$\overline{\mathbf P}^{\,5}
=\overline{\mathbf A}^{\,5}$
induces oppositely directed electromagnetic
currents in the two chirality sectors.
On the chirality-symmetric stationary branch,
$v_1=v_2=\bar v$, these currents have equal
magnitudes and therefore cancel, realizing
an externally maintained axial counterflow
without a net electromagnetic current.

A possible route toward generating such a counterflow
is provided by strain-induced axial gauge fields,
which couple with opposite signs to quasiparticles
of opposite chirality~\cite{Cortijo2015,pikulin2016}.
Strain-induced pseudomagnetic fields have been
predicted to modify the quasiparticle spectrum
of Weyl superconductors~\cite{Liu2017} and to
influence superconducting pairing and chiral
currents in inter-node spin-triplet states
\cite{Sukhachov2019}.

A spatially uniform static axial vector potential
$\mathbf A^5$ may be compensated by relaxation of
the relative condensate phase $\theta_r$, such that
the gauge-invariant axial condensate momentum
$\mathbf P^5=\mathbf A^5-\boldsymbol{\nabla}\theta_r/(2g)$
vanishes. A finite $\mathbf P^5$ may instead be
maintained through boundary-imposed relative phase
twists, constrained relative phase winding
$\oint\boldsymbol{\nabla}\theta_r\cdot d\boldsymbol{\ell}$
\cite{Tinkham2004}, nonuniform strain
generating an axial pseudomagnetic field
$\mathbf B^5=\boldsymbol{\nabla}\times\mathbf A^5$
\cite{Cortijo2015,pikulin2016}, or externally driven
chirality-dependent condensate currents.
Our analysis thus describes a constrained response
rather than an unconstrained equilibrium state,
whose experimental realization and stability
require a separate investigation.

The thermodynamic stability under axial counterflow
is examined in Appendix~\ref{Thermodynamic2}.
In particular, Appendix~\ref{app:axial_counterflow_stability}
shows that constrained relative phase winding provides a
possible mechanism for maintaining axial counterflow.
Furthermore, for repulsive inter-condensate coupling
$0<c<b$, the electromagnetic screening critical
point is not preempted by a local axial momentum
redistribution instability.
\subsection{Counterflow-induced relative Higgs spectroscopy}

Using the covariant derivatives in
Eq.~\eqref{covanderiv} and relations~(\ref{genmoment}), the momentum-dependent
terms of the FFLO Higgs Lagrangian
\eqref{FFLOLag} become
\begin{equation}\label{Lagmoment}
\begin{aligned}
\mathcal L_{\rm kin}\supset{}&
2v_1^2(eP_\mu-gP_\mu^5)^2+2v_2^2(eP_\mu+gP_\mu^5)^2
=2n(e^2P_\mu P^\mu+g^2P_\mu^5P_5^\mu)+4eg d P_\mu P_5^\mu,
\end{aligned}
\end{equation}
where $n=v_1^2+v_2^2$ and $d=v_2^2-v_1^2$.
Expanding the condensate amplitudes around the
symmetric stationary background as
$v_{1,2}=\bar v+h_v\mp X_v$, where $\bar v$
is the common stationary condensate amplitude
in the presence of the axial counterflow
[Eq.~\eqref{counterflow_Higgs_gap} in
Appendix~\ref{Thermodynamic2}], we obtain $d=4(\bar v+h_v)X_v$ and
the mixed vector--axial interaction term in~(\ref{Lagmoment}) becomes
\begin{equation}
\mathcal L_{\rm mix}
=16eg(\bar v+h_v)X_vP_\mu P_5^\mu.
\end{equation}
In the long-wavelength transverse optical limit
at fixed axial momentum, the leading interaction
with the electromagnetic probe becomes
\begin{equation}
\mathcal L_{\rm int}
=-16eg\bar v X_v\,\mathbf A_T\cdot
\overline{\mathbf P}^{\,5},
\label{higgs_probe_coupling}
\end{equation}
where $\mathbf A_T=(\delta\mathbf A)_T$ denotes
the transverse component of the electromagnetic
probe. For a Fourier component of the common phase,
$\theta_c(\mathbf r,t)=\theta_c(\mathbf Q,\omega)
e^{i(\mathbf Q\cdot\mathbf r-\omega t)}$,
where $\omega$ is the external probe frequency,
we have $\boldsymbol{\nabla}\theta_c
\to i\mathbf Q\theta_c$ in Fourier space.
The phase gradient is therefore parallel to
the wave vector $\mathbf Q$ and is purely
longitudinal, implying $\mathbf P_T=\mathbf A_T$. 

The interaction in Eq.~(\ref{higgs_probe_coupling})
acts as a source $J_X$ conjugate to the relative
amplitude, $\mathcal L_{\rm int}=J_XX_v$, with
\begin{equation}
J_X=-16eg\bar v\,\mathbf A_T\cdot
\overline{\mathbf P}^{\,5}.
\end{equation}
Including a phenomenological damping rate $\gamma_X$,
the equation of motion for the relative amplitude
$X_v=X/\sqrt{2}$ follows from
Eq.~\eqref{quadratic_Higgs_Lagrangian} as
\begin{equation}
2\left(
\partial_t^2+\gamma_X\partial_t+\bar\Omega_X^2
\right)X_v=J_X,
\end{equation}
 where the fixed-momentum relative Higgs gap
$\bar\Omega_X$ is given in
Appendix~\ref{Thermodynamic2}.

Fourier transforming with the convention
$X_v(t)\propto e^{-i\omega t}$ and defining
$X_v(\omega)=\chi_X^R(\omega)J_X(\omega)$,
we obtain the retarded relative Higgs
susceptibility within the standard linear
response formalism~\cite{Mahan}
\begin{equation}
\begin{aligned}
\chi_X^R(\omega)=\frac{1}{
2[4\bar v^2(b-c)-\omega^2-i\gamma_X\omega]}=\frac{1}{
2(\bar\Omega_X^2-\omega^2-i\gamma_X\omega)},
\end{aligned} 
\label{higgs_retarded_susceptibility}
\end{equation}
where the static limit ($\omega\to0$) of the relative
amplitude susceptibility is
\begin{equation}
\chi_X^R(0)=\frac{1}{8\bar v^2(b-c)}.
\end{equation}

\begin{figure}[t]
\centering
\includegraphics[width=0.6\textwidth]{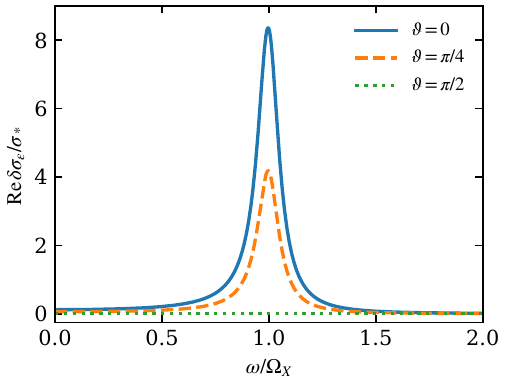}
\caption{
Relative Higgs contribution to the optical conductivity
for different probe polarizations, with
$\gamma_X/\bar\Omega_X=0.12$ and
$\sigma_*=(16eg\bar v)^2|\overline{\mathbf P}^{\,5}|^2/
(2\bar\Omega_X^3)$.
The curves are illustrative effective-theory results.
}
\label{fig:relative_higgs_optics}
\end{figure}

Within the standard electromagnetic linear response
formalism \cite{Mahan}, this interaction yields the correction
to the transverse electromagnetic response kernel
\begin{equation}
\delta K_{ij,T}(\omega)
=-\lambda_{T,i}\lambda_{T,j}\chi_X^R(\omega),
\end{equation}
where $\lambda_i=16eg\bar v\overline P_i^{\,5}$
and $\lambda_{T,i}$ denotes its transverse projection.
For a unit transverse polarization vector
$\boldsymbol{\epsilon}$, the corresponding optical
conductivity correction is
\begin{equation}
\delta\sigma_\epsilon(\omega)
=\frac{i}{\omega}
\epsilon_i\delta K_{ij,T}(\omega)\epsilon_j.
\end{equation}
Using Eq.~(\ref{higgs_retarded_susceptibility}),
its dissipative part at $\omega>0$ becomes
\begin{equation}
\operatorname{Re}\delta\sigma_\epsilon(\omega)=
\frac{(16eg\bar v)^2|\overline{\mathbf P}^{\,5}|^2
\gamma_X\cos^2\vartheta}
{2[(\bar\Omega_X^2-\omega^2)^2+\gamma_X^2\omega^2]},
\label{higgs-optical-conductivity}
\end{equation}
where $\vartheta$ is the angle between the probe
polarization $\boldsymbol{\epsilon}$ and the axial
background $\overline{\mathbf P}^{\,5}$.
As illustrated in Fig.~\ref{fig:relative_higgs_optics},
the relative Higgs mode produces an absorption
resonance near $\bar\Omega_X$, maximal for parallel
polarization when allowed by the transverse geometry,
and absent for perpendicular polarization. 

Several features distinguish this mechanism from
conventional supercurrent-induced Higgs spectroscopy.
First, the electromagnetic currents carried by
the negative- and positive-chirality condensates
are given, respectively, by
\begin{equation}
\mathbf j_1=-4ev_1^2(e\mathbf P-g\mathbf P^5),
\qquad
\mathbf j_2=-4ev_2^2(e\mathbf P+g\mathbf P^5).
\end{equation}
On the symmetric stationary branch, where
$v_1=v_2=\bar v$ and $\mathbf P=0$, these currents
reduce to
$\mathbf j_1=-\mathbf j_2
=4eg\bar v^2\overline{\mathbf P}^{\,5}$,
so that the net background electromagnetic current
vanishes, $\mathbf j_{\rm EM}=\mathbf j_1+\mathbf j_2=0$.
Nevertheless, the coupling in
Eq.~\eqref{higgs_probe_coupling} remains nonzero for
a probe polarization with a nonzero component
along the axial counterflow.
Thus, unlike conventional supercurrent-induced
Higgs spectroscopy, a net background
electromagnetic current is not required for
the linear optical excitation of the relative
Higgs mode. Instead, the optical activation
originates from the oppositely directed currents
of the two chirality condensates.

Second, as follows from
Eq.~\eqref{higgs-optical-conductivity},
the relative Higgs contribution to the optical
response is governed by the squared optical
coupling coefficient
$\kappa_X^2=256e^2g^2\bar v^2
|\overline{\mathbf P}^{\,5}|^2\cos^2\vartheta$.
According to Eq.~\eqref{counterflow_Higgs_gap},
the background-dependent condensate amplitude
satisfies
$\bar v^2=v_0^2-
2g^2|\overline{\mathbf P}^{\,5}|^2/(b+c)$.
In the weak-counterflow regime,
$2g^2|\overline{\mathbf P}^{\,5}|^2\ll|a|$,
we have $\bar v^2\simeq v_0^2$.
Consequently, while the optical coupling
coefficient is linear in the axial counterflow
momentum to leading order, the corresponding
relative Higgs contribution to the optical
response grows quadratically with
$|\overline{\mathbf P}^{\,5}|$.
Furthermore, the $\cos^2\vartheta$ dependence
provides a characteristic polarization selection
rule: the relative Higgs contribution is maximal
for a probe polarized along the axial counterflow
and vanishes for perpendicular polarization. Remarkably, the relative Higgs mode becomes
optically active even on the chirality-symmetric
stationary branch, $v_1=v_2=\bar v$, in the
presence of a finite axial counterflow.

\subsection{Anisotropic electromagnetic screening}
\label{sec:anisotropic_screening}

The same vector--axial mixing responsible for
the optical activation of the relative Higgs
mode also modifies the static electromagnetic
response. Unlike chirality selectivity in the
vector--axial response space, the anisotropy
considered here is spatial and originates from
the preferred direction established by the axial
counterflow $\overline{\mathbf P}^{\,5}$.
It therefore emerges even on the
chirality-symmetric stationary branch,
$v_1=v_2=\bar v$, without generating a net
background electromagnetic current.

Expanding Eq.~\eqref{counterflow_free_energy}
around the symmetric stationary background,
$n_0=2\bar v^2$ and $d_0=0$, we obtain
\begin{align}
\mathcal F^{(2)}
=2e^2n_0\mathbf P^2+\frac{b-c}{4}d^2+4eg d\,\mathbf P\cdot\overline{\mathbf P}^{\,5},
\end{align}
where the relaxation of the common amplitude
does not contribute at quadratic order.
At fixed axial momentum, minimizing with respect
to $d$ yields the linear amplitude response to
an electromagnetic perturbation
\begin{equation}
d=-\frac{8eg}{b-c}\mathbf P\cdot
\overline{\mathbf P}^{\,5}
+O(|\mathbf P|^3).
\label{induced_chirality_imbalance}
\end{equation}
Substituting this expression back into the
quadratic free energy gives
\begin{equation}
\mathcal F_{\rm eff}^{(2)}
=2e^2n_0\mathbf P^2
-\frac{16e^2g^2}{b-c}
(\mathbf P\cdot\overline{\mathbf P}^{\,5})^2.
\end{equation}
Writing
\begin{equation}
\mathcal F_{\rm eff}^{(2)}
=\frac12 P_i K_{ij}^{\rm eff}P_j,
\end{equation}
we obtain the amplitude-relaxed electromagnetic
kernel, $K_{ij}^{\rm eff}$, which also follows from the long-wavelength
static limit of the optical response, as
\begin{equation}
K_{ij}^{\rm eff}=8e^2\bar v^2\delta_{ij}
-\frac{32e^2g^2}{b-c}
\overline P_i^{\,5}\overline P_j^{\,5}.
\label{anisotropic_EM_kernel}
\end{equation}
The principal stiffnesses perpendicular and
parallel to the axial counterflow are therefore
\begin{align}
K_\perp&=4e^2n_0,\\
K_\parallel&=4e^2n_0-\frac{32e^2s}{b-c}
=\frac{16e^2n_0\alpha}{b-c},
\end{align}
where $\alpha$ is defined in relation~\eqref{rel}.
The thermodynamic stability of the symmetric
branch is examined in Appendix~\ref{Thermodynamic2},
where the critical counterflow $s_{\rm crit}$ is
given by Eq.~\eqref{EM_screening_instability}.
Although a first-order transition preempts this
instability in the quartic limit $\lambda=0$,
the higher-order interaction prevents this
preemption when the sufficient stability condition
\eqref{GL_global_stability_condition} is satisfied.
Thus at the thermodynamically accessible critical point
\begin{equation}
 K_\parallel=0,\qquad K_\perp>0,\qquad
 v_1^2=v_2^2=\frac{2|a|}{3b+c}.
\end{equation}
As demonstrated in Appendix~\ref{Thermodynamic2},
the symmetric configuration loses stability at
\begin{equation}
s_{\rm crit}=\frac{|a|(b-c)}{2(3b+c)}.
\end{equation}
In the quartic limit $\lambda=0$, this instability
is preempted by a first-order transition, whereas
for $\lambda$ satisfying
Eq.~\eqref{GL_global_stability_condition}, the
transition is continuous and both condensates
remain finite at $s=s_{\rm crit}$.
This is distinct from the null eigenchannel of the combined vector--axial
London matrix that is, here the axial momentum is fixed and both condensates survive.
In a single-chirality state the electromagnetic stiffness at compensated
momentum remains $4e^2n_{\rm sc}>0$.
Unlike the interaction-driven relative Higgs
softening at $c=b$, the counterflow-induced
screening critical point at fixed $c<b$ occurs
at a finite fixed-momentum relative Higgs gap.
Indeed, Eq.~\eqref{counterflow_Higgs_gap} gives
\begin{equation}
\bar\Omega_{X,\mathrm{crit}}^2
=\frac{8|a|(b-c)}{3b+c}>0.
\label{finite_Higgs_screening_criticality}
\end{equation}
The disappearance of the parallel electromagnetic
stiffness therefore originates from the coupling
between the relative amplitude and electromagnetic
momentum rather than from the vanishing of the
fixed-momentum relative Higgs gap.

To examine the spatial magnetic response, consider
a superconducting half-space $x>0$ with
$\overline{\mathbf P}^{\,5}\parallel\hat{\mathbf y}$
and a transverse vector potential $A_y(x)$,
such that $B_z=\partial_x A_y$.

The half-space geometry employed here should be understood as a local planar approximation to a superconducting system in which a finite axial condensate momentum is maintained by global phase constraints or external driving. A superconducting ring with constrained relative phase winding provides a possible realization, provided that its curvature radius and transverse dimensions are much larger than the relevant penetration lengths. The assumed axial counterflow is parallel to the surface and therefore compatible with the absence of normal condensate currents at the boundary. The half-space geometry itself does not provide a mechanism for maintaining the counterflow. Accordingly, the following calculation describes the magnetic response about a constrained axial background rather than the unconstrained equilibrium response of an isolated half-space.

Including the Maxwell and relative amplitude
gradient terms, the quadratic free-energy density
becomes
\begin{equation}
\begin{aligned}
\mathcal F^{(2)}=
\frac12(\partial_x A_y)^2+\frac12 K_0 A_y^2+(\partial_x X_v)^2+m_X^2X_v^2+\ell A_yX_v,
\end{aligned}
\end{equation}
where $K_0=8e^2\bar v^2$,
$m_X^2=\bar\Omega_X^2$, and
$\ell=16eg\bar v|\overline{\mathbf P}^{\,5}|$.
Eliminating $X_v$ in Fourier space yields the
momentum-dependent electromagnetic stiffness
\begin{equation}
K_\parallel(Q)=K_0-
\frac{\ell^2}{2(Q^2+m_X^2)},
\end{equation}
whose homogeneous limit reproduces
Eq.~\eqref{anisotropic_EM_kernel} in the
parallel channel.
The coupled Euler--Lagrange equations admit
solutions proportional to $e^{-kx}$, with
\begin{equation}
(K_0-k^2)(m_X^2-k^2)-\frac{\ell^2}{2}=0.
\end{equation}
The corresponding inverse penetration lengths are
\begin{equation}
k_\pm^2=
\frac{K_0+m_X^2
\pm\sqrt{(K_0-m_X^2)^2+2\ell^2}}{2}.
\end{equation}
As $s\to s_{\rm crit}^{-}$, the condition
$K_0m_X^2\to\ell^2/2$ implies
$k_-\to0$ and $k_+^2\to K_0+m_X^2$.
Thus, one coupled penetration length diverges,
whereas the perpendicular electromagnetic
response retains the finite London penetration
length $1/\sqrt{K_0}$.

To determine the magnetic contribution of the
diverging mode, we impose the boundary conditions
\begin{equation}
B_z(0)=B_{\rm ext},\qquad
\partial_xX_v(0)=0,
\label{magnetic_boundary_conditions}
\end{equation}
where the latter follows from the absence of an
additional surface free-energy contribution.
The magnetic field profile is then
\begin{equation}
\frac{B_z(x)}{B_{\rm ext}}
=w_+e^{-k_+x}+w_-e^{-k_-x},
\label{magnetic_field_profile}
\end{equation}
with the magnetic weights
\begin{equation}
w_+=\frac{K_0-k_-^2}{k_+^2-k_-^2},
\qquad
w_-=\frac{k_+^2-K_0}{k_+^2-k_-^2},
\label{magnetic_mode_weights}
\end{equation}
satisfying $w_++w_-=1$.
At the critical point, these weights approach
\begin{equation}
w_+\longrightarrow\frac{K_0}{K_0+m_X^2},
\qquad
w_-\longrightarrow\frac{m_X^2}{K_0+m_X^2}>0.
\label{critical_magnetic_weights}
\end{equation}
As illustrated in Fig.~\ref{fig:magnetic_penetration},
the magnetic field develops a long-range component
as the critical counterflow is approached.
For the chosen parameters, this component retains
$20\%$ of the applied magnetic field in the
critical linear-response limit, while the
remaining $80\%$ is screened over a finite
penetration length.

The diverging mode therefore retains a finite
magnetic weight. Consequently, the integrated
magnetic penetration depth
\begin{equation}
\Lambda_\parallel
=\frac{1}{B_{\rm ext}}\int_0^\infty B_z(x)\,dx
=\frac{w_+}{k_+}+\frac{w_-}{k_-}
\label{integrated_magnetic_penetration}
\end{equation}
exhibits the critical divergence
\begin{equation}
\Lambda_\parallel\propto
(s_{\rm crit}-s)^{-1/2},
\qquad
\Lambda_\perp=\frac{1}{\sqrt{K_0}}<\infty.
\end{equation}
This establishes a direction-selective critical suppression of static magnetic screening while both chirality condensates remain equal and finite. The divergence is understood strictly in the linear-response limit, with $B_{\rm ext}\to0$ taken before $s\to s_{\rm crit}^{-}$. Indeed, using $B_z=\partial_x A_y$ and $A_y(\infty)=0$, the surface electromagnetic momentum perturbation satisfies $A_y(0)=-B_{\rm ext}\Lambda_\parallel$ in the transverse gauge used here. Consequently, at any fixed nonzero applied field, the predicted electromagnetic and relative amplitude perturbations increase as the critical point is approached. Moreover, the vanishing quadratic stiffness of the coupled soft mode enhances the importance of higher-order terms, restricting the validity of the linear approximation to progressively weaker applied fields. The critical divergence therefore characterizes the infinitesimal-field response of the constrained symmetric state and does not imply an unbounded penetration depth at finite applied field. In a finite sample, the half-space approximation additionally ceases to be valid when the diverging penetration length becomes comparable to the relevant sample dimensions. The nonlinear magnetic response, possible field-induced changes in the condensate configuration, and the influence of relaxation of the imposed axial constraint are beyond the scope of the present analysis.

\begin{figure*}[t]
\centering
\includegraphics[width=0.85\textwidth]
{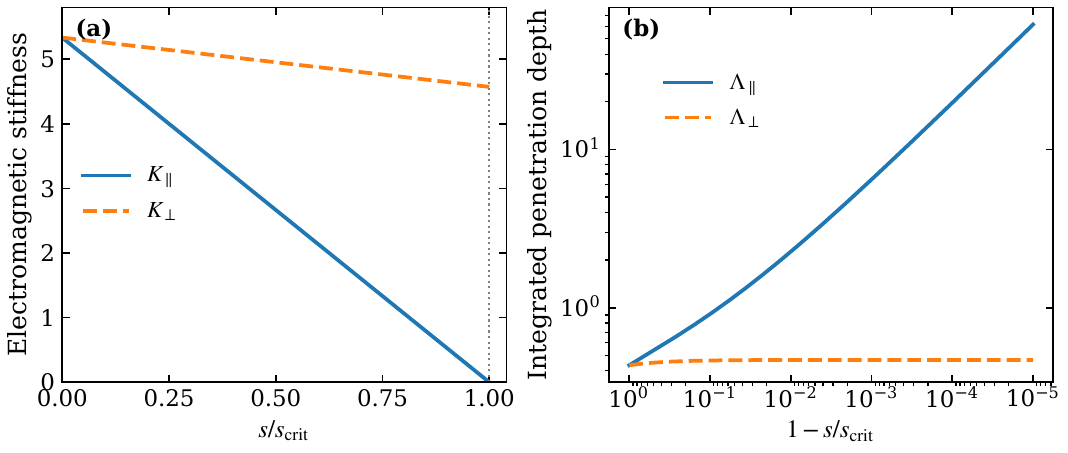}
\caption{Anisotropic electromagnetic screening
under maintained axial counterflow for $a=-1$,
$b=1$, $c=0.5$, $\lambda=0.1$, and $e=1$.
(a) Principal electromagnetic stiffnesses
$K_\parallel$ and $K_\perp$.
(b) Integrated magnetic penetration depths
$\Lambda_\parallel$ and $\Lambda_\perp$.
As $s\to s_{\rm crit}^{-}$, the parallel stiffness
vanishes and the corresponding penetration depth
diverges, whereas the perpendicular response
remains finite.}
\label{fig:GL_axial_screening}
\end{figure*}

Figure~\ref{fig:GL_axial_screening} illustrates
the anisotropic electromagnetic response for
$a=-1$, $b=1$, $c=0.5$, $\lambda=0.1$, and $e=1$.
For these parameters, $s_{\rm crit}=1/14$,
$n_{\rm crit}=8/7$, and the limiting magnetic
weights are $w_+=4/5$ and $w_-=1/5$.
The sufficient global stability condition
\eqref{GL_global_stability_condition} is satisfied,
ensuring that the screening critical point is
not preempted by a first-order transition.
\section{Discussion and Conclusions}

\begin{figure}[t]
\centering
\includegraphics[width=0.6\textwidth]
{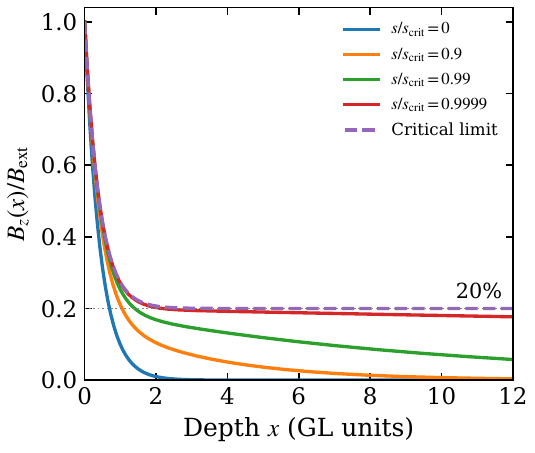}
\caption{Normalized magnetic field profiles
for different axial counterflow strengths,
using the same parameters as in
Fig.~\ref{fig:GL_axial_screening}.
As $s\to s_{\rm crit}^{-}$, the long-range
magnetic contribution approaches
$w_-=1/5$, corresponding to a residual
field of $20\%$ of the applied magnetic
field in the critical linear-response limit.}
\label{fig:magnetic_penetration}
\end{figure}

We have investigated the collective excitations,
phase stability, and electromagnetic response of
competing intra-node pairing condensates in Weyl
superconductors. The microscopic Dirac--Nambu
interaction model identifies common and relative
amplitude and phase channels, while an extended
GL theory demonstrates how inter-condensate
repulsion drives relative Higgs softening at
finite condensate amplitudes. Higher-order
condensate interactions stabilize an intermediate
chirality-asymmetric superconducting phase,
allowing continuous evolution from symmetric
pairing to complete chirality selection, accompanied
by a chirality-selective response in the
vector--axial sector.

An externally maintained axial condensate counterflow
enables linear electromagnetic excitation of the
relative Higgs mode even on the chirality-symmetric
stationary branch, where the oppositely directed
electromagnetic currents of the two condensates
cancel. The same coupling suppresses the
electromagnetic stiffness along the spatial
direction of the counterflow, providing a
nonanomalous mechanism for spatial anisotropy
without spontaneous chirality imbalance.
At fixed axial condensate momentum, we establish
a sufficient global stability condition under
which the parallel stiffness vanishes continuously
while the perpendicular stiffness, both condensate
amplitudes, and the fixed-momentum relative Higgs
gap remain finite. The corresponding coupled
electromagnetic and relative amplitude mode
retains a finite magnetic weight, resulting in
a direction-dependent critical divergence of the
integrated magnetic penetration depth under the
specified boundary conditions.

Polarization-resolved optical spectroscopy, anisotropic magnetic screening, and directional kinetic inductance measurements may thus provide complementary probes of relative amplitude fluctuations in Weyl superconductors. The predicted critical divergence of the magnetic penetration depth pertains to the infinitesimal-field response of a constrained axial counterflow state in the half-space limit. Its manifestation in finite samples depends on the physical mechanism maintaining the counterflow, the sample geometry, and the nonlinear electromagnetic response near criticality. A microscopic determination of the effective GL coefficients, the effects of explicit axial symmetry breaking, and the experimental realization, lifetime, and nonlinear magnetic response of maintained axial counterflow remain important directions for future work.

\appendix
\section{Explicit BdG pairing structure and charge assignments}
\label{app:pairing_structure}

To complement the covariant formulation presented
in the main text, we provide an explicit
representation of the pairing structure in the
BdG basis. This representation allows us to
identify the BCS and FFLO pairing channels and
their transformation properties under the vector
and axial symmetries.

In the Nambu basis defined in Eq.~\eqref{nambu},
the pairing matrix $\hat{\Delta}$ contains
contributions from both intra-node (FFLO) and
inter-node (BCS) pairing, with
\begin{equation}\label{pairings}
\hat{\Delta}_{\rm F}=
\begin{pmatrix}
\mathbf{0}_2 & \Delta_{{\rm F}-}\mathbb{I}_2\\
\Delta_{{\rm F}+}\mathbb{I}_2 & \mathbf{0}_2
\end{pmatrix},
\qquad
\hat{\Delta}_{\rm B}=
\begin{pmatrix}
\Delta_{\rm B}\mathbb{I}_2 & \mathbf{0}_2\\
\mathbf{0}_2 & -\Delta_{\rm B}\mathbb{I}_2
\end{pmatrix},
\end{equation}
where $\Delta_{{\rm F}\pm}$ denote the
chirality-resolved intra-node pairing amplitudes
and $\Delta_{\rm B}$ denotes the inter-node
pairing amplitude.

For real and symmetric FFLO pairing,
$\Delta_{{\rm F}-}=\Delta_{{\rm F}+}=\Delta_{\rm F}$,
the corresponding $8\times8$ BdG pairing matrices
reduce to
\begin{equation}
H_{\rm F}^{\rm pair}
=\Delta_{\rm F}\Gamma_0,
\qquad
H_{\rm B}^{\rm pair}
=\Delta_{\rm B}\Sigma_1.
\end{equation}
Consequently, in the covariant formulation
of Eq.~\eqref{covLag}, the pairing matrices become
\begin{equation}\label{pairings1}
\mathcal{M}_{\rm F}
=\Delta_{\rm F}\mathbb{I}_8,
\qquad
\mathcal{M}_{\rm B}
=\Delta_{\rm B}\Gamma^0\Sigma_1.
\end{equation}

Under vector and axial transformations generated
by $\Sigma_3$ and $\Gamma^5$, respectively,
the Nambu spinor transforms as
\begin{equation}\label{gaugetrans}
\Psi\to e^{i(\Sigma_3\varphi+\Gamma^5\theta)}\Psi,
\qquad
\bar\Psi\to
\bar\Psi e^{i(\Sigma_3\varphi+\Gamma^5\theta)}.
\end{equation}
Explicitly, their action on the Nambu components is
\begin{equation}
\Psi\to
\begin{pmatrix}
e^{i(\varphi-\theta)}\Phi_-\\
e^{i(\varphi+\theta)}\Phi_+\\
e^{-i(\varphi+\theta)}\Phi_+^c\\
-e^{-i(\varphi-\theta)}\Phi_-^c
\end{pmatrix}
\end{equation}
and pairing amplitudes therefore transform as
\begin{equation}\label{chargeeigentrans}
\begin{aligned}
\Delta_{{\rm F}-}&\to
e^{2i(\varphi-\theta)}\Delta_{{\rm F}-},\\
\Delta_{{\rm F}+}&\to
e^{2i(\varphi+\theta)}\Delta_{{\rm F}+},\\
\Delta_{\rm B}&\to
e^{2i\varphi}\Delta_{\rm B}.
\end{aligned}
\end{equation}
Thus, the BCS condensate is axially neutral,
whereas the two FFLO condensates carry equal
vector charges and opposite axial charges,
as summarized in Table~\ref{chargetable}.

For general real FFLO pairing amplitudes, the covariant mass matrix can be expressed in terms of the physical chirality projectors $P^\chi_\pm=(I_8\pm\chi)/2$ as
\begin{equation}
\mathcal{M}_{\rm F}
=\Delta_{{\rm F}+}P^\chi_+
+\Delta_{{\rm F}-}P^\chi_-
=\Delta_c I_8+\Delta_r\chi,
\end{equation}
where $\Delta_{c,r}=(\Delta_{{\rm F}+}\pm\Delta_{{\rm F}-})/2$. Since $[\chi,\Gamma^\mu]=0$, the covariant formulation remains valid for unequal pairing amplitudes.
Since \(\chi\) has eigenvalues \(s=\pm1\), the eigenvalues of \(H_{\rm F}\) become
\[
E_s=\pm\sqrt{\mathbf p^2+(\Delta_c+s\Delta_r)}.
\]
Therefore, unequal gap magnitudes reduce the fourfold degeneracy to twofold degeneracy, while preserving the relativistic-like dispersion in each chirality sector. Although the covariant formulation can be extended to unequal pairing amplitudes, the residual canonical symmetry $U(1)_{\Sigma_2}$ is specific to the symmetric configuration.
 In the chirality-symmetric limit, $\Delta_{{\rm F}-}=\Delta_{{\rm F}+}=\Delta_{\rm F}$, the mass matrix reduces to $\Delta_{\rm F}I_8$, and the residual canonical symmetry $U(1)_{\Sigma_2}$ is preserved.

\section{Thermodynamic stability and chirality selection}
\label{Thermodynamic1}

To determine whether the relative Higgs softening is
preempted by a first-order transition, we examine the
thermodynamic stability of the competing condensate
configurations. Substitution of the symmetric and
asymmetric solutions, Eqs.~\eqref{GL_symmetric_solution}
and \eqref{GL_asymmetric_solution}, into the GL potential
gives, respectively,
\begin{equation}
V_{\rm sym}=-\frac{a^2}{b+c},
\qquad
V_{\rm asym}=-\frac{a^2}{b+c}
-\frac{(c-b)^2}{64\lambda}.
\label{GL_asymmetric_energy}
\end{equation}
Consequently,
\begin{equation}
V_{\rm asym}-V_{\rm sym}
=-\frac{(c-b)^2}{64\lambda}<0,
\label{GL_asymmetric_energy_difference}
\end{equation}
whenever the asymmetric solution exists with $c>b$
and $|d_0|\leq n_0$. Owing to the separable dependence
of Eq.~\eqref{GL_density_imbalance_potential} on $n$
and $d$, the symmetric configuration for $c\leq b$
and the admissible asymmetric configuration for
$c>b$ constitute the global minima in their
respective parameter regimes.
The relative Higgs softening at $c=b$ thus marks
the continuous onset of spontaneous chirality
imbalance, characterized by $|d_0|\propto(c-b)^{1/2}$,
rather than being preempted by a first-order transition
within the present uniform GL model.

\begin{figure*}[t]
\centering
\includegraphics[width=0.98\textwidth]
{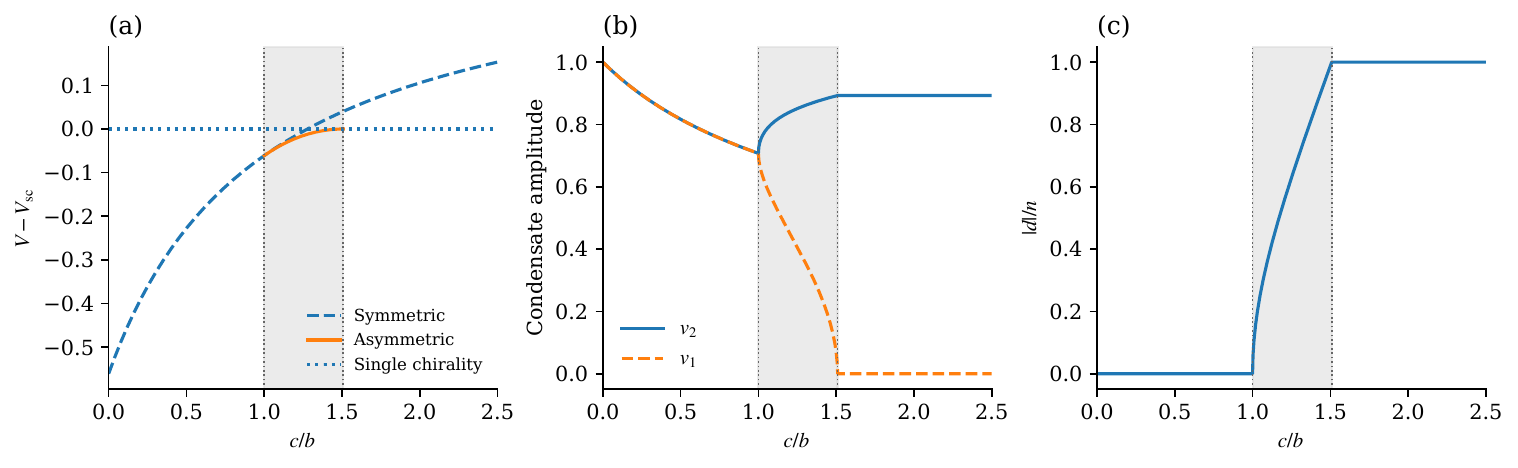}
\caption{Thermodynamic phase structure of the
extended GL potential for
$a=-1$, $b=1$, and $\lambda=0.1$ in
dimensionless units.
(a) Free energies of the symmetric,
asymmetric, and single-chirality configurations
relative to $V_{\rm sc}$.
(b) Equilibrium chirality-resolved condensate
amplitudes.
(c) Normalized chirality imbalance
$|v_2^2-v_1^2|/(v_1^2+v_2^2)$.
The shaded region denotes the intermediate
chirality-asymmetric superconducting phase.
The vertical dotted lines indicate the onset
of spontaneous chirality imbalance at $c=b$
and complete chirality selection at
$c=c_*\simeq1.5085b$.}
\label{fig:GL_thermodynamic_stability}
\end{figure*}

With increasing inter-condensate coupling $c$, the
chirality imbalance grows until the asymmetric
configuration reaches the boundary $|d_0|=n_0$,
at which one condensate vanishes continuously.
The surviving condensate density $n_{\rm sc}$ satisfies
\begin{equation}
a+bn_{\rm sc}+4\lambda n_{\rm sc}^3=0,
\label{GL_single_chirality_density}
\end{equation}
and the corresponding energy is
\begin{equation}
V_{\rm sc}=-\frac{b}{2}n_{\rm sc}^2
-3\lambda n_{\rm sc}^4.
\label{GL_single_chirality_energy}
\end{equation}
Complete chirality selection occurs at the critical
coupling
\begin{equation}
c_*=b+8\lambda n_{\rm sc}^2,
\label{GL_single_chirality_boundary}
\end{equation}
beyond which the global minimum lies on the boundary
$|d|=n$. The resulting equilibrium phase structure is
\begin{equation}
\begin{cases}
-b<c\leq b:
&v_1=v_2\neq0,\\
b<c<c_*:
&v_1\neq v_2,\quad v_1v_2\neq0,\\
c\geq c_*:
&v_1v_2=0,\quad v_1^2+v_2^2\neq0.
\end{cases}
\label{chirality_phase_conditions}
\end{equation}
Figure~\ref{fig:GL_thermodynamic_stability} illustrates
these three regimes through their free energies,
equilibrium condensate amplitudes, and normalized
chirality imbalance
\begin{equation}
\mathcal C=\frac{|v_2^2-v_1^2|}{v_1^2+v_2^2}.
\label{GL_chirality_order_parameter}
\end{equation}
In the quartic limit $\lambda\to0$, the two critical
couplings coincide, and the intermediate
chirality-asymmetric phase disappears. The eighth-order
contribution therefore removes the accidental
degeneracy at $c=b$ and stabilizes the intermediate
phase.

\section{Thermodynamic stability under axial counterflow}
\label{Thermodynamic2}

\subsection{Local stability and competing condensate configurations}

For a static, purely spatial axial background,
we define the counterflow parameter
$s=g^2|\overline{\mathbf P}^{\,5}|^2$.
The corresponding homogeneous free energy is
\begin{equation}
\mathcal F=V_{\rm F}(n,d)
+2n(e^2\mathbf P^2+s)
+4eg d\,\mathbf P\cdot\overline{\mathbf P}^{\,5}.
\label{counterflow_free_energy}
\end{equation}
On the symmetric stationary branch, $d=0$ and
$\mathbf P=0$, the axial background shifts the
quadratic GL coefficient as $a\to a+2s$.
Consequently, Eqs.~\eqref{GL_symmetric_solution}
and \eqref{quadratic_Higgs_Lagrangian} yield
\begin{equation}
\bar v^2=\frac{|a|-2s}{b+c},\qquad
\bar\Omega_X^2=4\bar v^2(b-c),
\label{counterflow_Higgs_gap}
\end{equation}
for $-b<c<b$ and $s<|a|/2$, where
$\bar\Omega_X$ is the fixed-momentum relative
Higgs gap.

To examine the thermodynamic stability of this
branch, we allow the electromagnetic momentum
$\mathbf P$ to relax while keeping the axial
momentum fixed. In the absence of an imposed
electromagnetic current or twist, minimization
of Eq.~\eqref{counterflow_free_energy} with
respect to $\mathbf P$ gives
\begin{equation}
\mathbf P_{\rm eq}
=-\frac{g}{e}\frac{d}{n}\overline{\mathbf P}^{\,5},
\label{equilibrium_vector_momentum}
\end{equation}
and hence
\begin{equation}
\mathcal F_{\rm eq}=(a+2s)n+\frac{b+c}{4}n^2
+\left(\frac{b-c}{4}-\frac{2s}{n}\right)d^2
+\lambda d^4.
\label{relaxed_background_energy}
\end{equation}
The normal state at $n=0$ has zero energy, while
the symmetric stationary branch, given by
Eq.~\eqref{counterflow_Higgs_gap}, has
\begin{equation}
n_0(s)=\frac{2(|a|-2s)}{b+c},
\qquad
\mathcal F_{\rm sym}=-\frac{(|a|-2s)^2}{b+c}.
\label{counterflow_symmetric_energy}
\end{equation}
Minimizing Eq.~\eqref{relaxed_background_energy}
with respect to $n$ near this branch yields
\begin{equation}
\mathcal F_{\rm rel}=\mathcal F_{\rm sym}
+\alpha d^2+\lambda_{\rm eff}d^4+O(d^6),
\end{equation}
where
\begin{equation}
\alpha=\frac{b-c}{4}-\frac{2s}{n_0},
\qquad
\lambda_{\rm eff}=\lambda-
\frac{4s^2}{(b+c)n_0^4}.
\label{rel}
\end{equation}
The local stability threshold of the symmetric
branch at fixed axial momentum is determined
by $\alpha=0$, giving
\begin{equation}
s_{\rm crit}=\frac{|a|(b-c)}{2(3b+c)},
\qquad
n_{\rm crit}=\frac{4|a|}{3b+c}.
\label{EM_screening_instability}
\end{equation}
In the quartic limit $\lambda=0$, comparison
of the symmetric and single-chirality free energies
shows that a first-order transition preempts
this instability at
\begin{equation}
s_{\rm tr}=\frac{|a|}{2}
\left(1-\sqrt{\frac{b+c}{2b}}\right)
<s_{\rm crit}.
\label{axial_induced_transition}
\end{equation}
We now establish a sufficient condition under which
the higher-order interaction prevents this preemption.

\subsection{Global stability of the screening critical point}
\label{app:screening_stability}

Introducing $B=b+c>0$, $t=n/n_0$, and $y=d/n_0$,
the free energy difference
$\Delta\mathcal F=\mathcal F_{\rm eq}
-\mathcal F_{\rm sym}$ becomes
\begin{equation}
\begin{aligned}
\Delta\mathcal F=
\frac{Bn_0^2}{4}(t-1)^2+\alpha n_0^2y^2+2sn_0\frac{t-1}{t}y^2+\lambda n_0^4y^4,
\end{aligned}
\end{equation}
where $|y|\leq t$ and $\alpha\geq0$ for
$0\leq s\leq s_{\rm crit}$.
For $t\geq1$, all terms are nonnegative.
For $0<t\leq t_0=Bn_0/(Bn_0+8s)$,
the first and third terms together are bounded
below by
\begin{equation}
\frac{Bn_0^2}{4}(1-t)^2
-2sn_0t(1-t)\geq0.
\end{equation}
For $t_0<t<1$, completing the square yields
\begin{equation}
\begin{aligned}
\Delta\mathcal F=\frac{Bn_0^2}{4}
\left[t-1+\frac{4sy^2}{Bn_0t}\right]^2
+\alpha n_0^2y^2+\left(\lambda n_0^4-
\frac{4s^2}{Bt^2}\right)y^4.
\end{aligned}
\end{equation}
Consequently, $\lambda>4s^2/(Bn_0^4t_0^2)$
ensures that the symmetric configuration is the
unique global minimum in $(n,d)$, with the
normal state also having higher energy.
Since this bound increases monotonically with
$s$ over $0\leq s\leq s_{\rm crit}$, a sufficient
global stability condition is
\begin{equation}
\lambda>
\frac{4s_{\rm crit}^2}{(b+c)n_{\rm crit}^4}
\left(1+\frac{8s_{\rm crit}}
{(b+c)n_{\rm crit}}\right)^2.
\label{GL_global_stability_condition}
\end{equation}
This condition also ensures $\lambda_{\rm eff}>0$
at $s=s_{\rm crit}$. Coercivity of the potential
and uniqueness of the critical minimum imply
that the emerging asymmetric minima approach
the critical configuration continuously, with
\begin{equation}
d^2=-\frac{\alpha}{2\lambda_{\rm eff}}
+O(\alpha^2)
\end{equation}
just above $s_{\rm crit}$.
The screening critical point therefore marks
a continuous transition to a chirality-asymmetric
state, with both condensates remaining finite.

At fixed uniform axial momentum, the nonnegative
canonical spatial gradient and Maxwell energies
cannot lower the bulk free energy below its
homogeneous minimum. The above analysis establishes
global stability under the prescribed axial
background. Local stability against spatial
redistribution of the axial momentum is examined
in the following subsection.

\subsection{Constrained axial counterflow and local stability}
\label{app:axial_counterflow_stability}

A spatially uniform axial vector potential may be
compensated by relaxation of the relative condensate
phase. However, a finite axial condensate momentum
may be maintained in a superconducting ring through
constrained phase winding, analogous to the
conventional fluxoid constraint~\cite{Tinkham2004}.
Single-valuedness of the two condensates requires
\begin{equation}
\oint\boldsymbol{\nabla}\theta_i\cdot
d\boldsymbol{\ell}=2\pi N_i,
\qquad N_i\in\mathbb Z.
\end{equation}
Using $\theta_r=(\theta_2-\theta_1)/2$ and the
gauge-invariant axial condensate momentum
$\mathbf P^5=\mathbf A^5-
\boldsymbol{\nabla}\theta_r/(2g)$, we obtain
\begin{equation}
\oint\mathbf P^5\cdot d\boldsymbol{\ell}
=\Phi_5-\frac{\pi}{2g}(N_2-N_1),
\label{axial_fluxoid_constraint}
\end{equation}
where $\Phi_5=\oint\mathbf A^5\cdot
d\boldsymbol{\ell}$ denotes the axial flux.
For a uniform thin ring of circumference $L$,
the tangential axial condensate momentum is
therefore
\begin{equation}
\overline P^5=\frac{1}{L}
\left[\Phi_5-\frac{\pi}{2g}(N_2-N_1)\right].
\end{equation}
A purely axial counterflow with vanishing
electromagnetic momentum additionally requires
a compatible electromagnetic flux and common
phase winding. Within a fixed winding sector,
the axial counterflow cannot generally be
eliminated by smooth relative phase relaxation,
although spatial redistribution of the axial
momentum remains possible.

To examine local stability against such
redistribution, we use the amplitude-relaxed
free-energy density of the symmetric branch,
Eq.~\eqref{counterflow_symmetric_energy}.
The corresponding longitudinal axial stiffness is
\begin{equation}
K_{5,\parallel}
=\frac{\partial^2\mathcal F_{\rm sym}}
{\partial(\overline P^5)^2}
=\frac{8g^2}{b+c}(|a|-6s).
\label{axial_longitudinal_stiffness}
\end{equation}
The perpendicular axial stiffness is
\begin{equation}
K_{5,\perp}=4g^2n_0>0.
\end{equation}
At quadratic order, axial momentum fluctuations
couple to the common amplitude, whereas
electromagnetic momentum fluctuations couple
to the relative amplitude. These two sectors
decouple on the chirality-symmetric background.
The longitudinal axial stiffness vanishes at
\begin{equation}
s_{\rm axial}=\frac{|a|}{6}.
\label{axial_redistribution_instability}
\end{equation}
Comparison with Eq.~\eqref{EM_screening_instability}
gives
\begin{equation}
s_{\rm crit}<s_{\rm axial},
\qquad 0<c<b.
\end{equation}
In particular, at the electromagnetic screening
critical point,
\begin{equation}
K_{5,\parallel}^{\rm crit}
=\frac{32g^2|a|c}{(b+c)(3b+c)}>0.
\label{critical_axial_stiffness}
\end{equation}
Thus, for repulsive inter-condensate coupling
$0<c<b$, the electromagnetic screening critical
point is not preempted by a local longitudinal
axial momentum redistribution instability.

For the parameters used in
Fig.~\ref{fig:GL_axial_screening},
$a=-1$, $b=1$, $c=0.5$, and $\lambda=0.1$,
we obtain
\begin{equation}
s_{\rm crit}=\frac{1}{14},
\qquad
s_{\rm axial}=\frac{1}{6},
\qquad
\frac{s_{\rm axial}}{s_{\rm crit}}=\frac{7}{3}.
\end{equation}
Together with the sufficient global stability
condition~\eqref{GL_global_stability_condition},
these results demonstrate that the electromagnetic
screening critical point can be approached without
either a first-order transition at fixed axial
momentum or a local axial momentum redistribution
instability.

This analysis establishes local quadratic stability
against axial momentum redistribution within a
fixed winding sector. It does not, however,
exclude nonperturbative relaxation through phase
slips or transitions to spatially nonuniform
states. The lifetime of the constrained axial
counterflow and its experimental realization
require a separate investigation.


\begin{thebibliography}{99}

\bibitem{Murotani2017} Y. Murotani, N. Tsuji, and H. Aoki, {\it Phys. Rev. B} {\bf 95}, 104503 (2017).

\bibitem{Pekker2015} D. Pekker and C. M. Varma,
{\it Annu. Rev. Condens. Matter Phys.} {\bf 6}, 269 (2015).

\bibitem{Shimano2020} R. Shimano and N. Tsuji, {\it Annu. Rev. Condens. Matter Phys.} {\bf 11}, 103 (2020).

\bibitem{Anderson1} P.W. Anderson, {\it Phys. Rev.} {\bf 110}, 827 (1958).

\bibitem{Anderson2} P.W. Anderson, {\it Phys. Rev.} {\bf 112}, 1900 (1958).

\bibitem{Anderson1963} P. W. Anderson, {\it Phys. Rev.} {\bf 130}, 439 (1963).

\bibitem{Higgs} P.W. Higgs, {\it Phys. Lett.} {\bf 12}, 134 (1964).

\bibitem{Weinberg1996} S. Weinberg, ``The Quantum Theory of Fields, Vol. II", Cambridge University Press (1996).

\bibitem{ZyuzinBurkov2012} A. A. Zyuzin and A. A. Burkov, {\it Phys. Rev. B} {\bf 86}, 115133 (2012).

\bibitem{Burkov2} A. A. Burkov, {\it J. Phys.: Condens. Matter} {\bf 27}, 113201 (2015).

\bibitem{Xu2015} S.-Y. Xu et al., {\it Science} {\bf 349}, 613 (2015).


\bibitem{Ilan} R. Ilan, A. G. Grushin and D. I. Pikulin, {\it Nat. Rev. Phys.} {\bf 2}, 29 (2020).
\bibitem{Son2013} D. T. Son and B. Z. Spivak, {\it Phys. Rev. B} {\bf 88}, 104412 (2013).

\bibitem{Nielsen1983} H. B. Nielsen and M. Ninomiya, {\it Phys. Lett. B} {\bf 130}, 389 (1983).
\bibitem{Bednik2016} G. Bednik, A. A. Zyuzin and A. A. Burkov, {\it New J. Phys.} {\bf 18}, 085002 (2016).


\bibitem{valley_review} J. R. Schaibley, H. Yu, G. Clark, P. Rivera,
J. S. Ross, K. L. Seyler, W. Yao, and X. Xu,
{\it Nat. Rev. Mater.} {\bf 1}, 16055 (2016).

\bibitem{BCS} J. Bardeen, L.N. Cooper and J.R. Schrieffer, {\it Phys. Rev.} {\bf 108}, 1175 (1957).

\bibitem{FFLO} P. Fulde and R. A. Ferrell, {\it Phys. Rev.} {\bf 135}, A550 (1964).

\bibitem{LO} A. I. Larkin and Yu. N. Ovchinnikov,
{\it Sov. Phys. JETP} {\bf 20}, 762 (1965).

\bibitem{Meng2012} T. Meng and L. Balents, {\it Phys. Rev. B} {\bf 86}, 054504 (2012).

\bibitem{Cho2012} G. Y. Cho, J. H. Bardarson, Y. M. Lu, J. E. Moore, {\it Phys. Rev. B} {\bf 86}, 214514 (2012).

\bibitem{Bednik2015} G. Bednik, A. A. Zyuzin, A. A. Burkov, {\it Phys. Rev. B} {\bf 92}, 035153 (2015).

\bibitem{Wei} H. Wei, S.-P. Chao and V. Aji, {\it Phys. Rev. B} {\bf 89}, 014506 (2014).

\bibitem{Fang2023} J. Fang, C. Zhang, and Z. Ma, {\it Phys. Rev. B} {\bf 107}, 144512 (2023).
\bibitem{Cortijo2015} A. Cortijo, Y. Ferreiros, K. Landsteiner and M. A. H. Vozmediano, {\it Phys. Rev. Lett.} {\bf 115}, 177202 (2015).

\bibitem{pikulin2016} D. I. Pikulin, A. Chen, and M. Franz, {\it Phys. Rev. X} {\bf 6}, 041021 (2016).
\bibitem{Moor2017} A. Moor, A. F. Volkov, and K. B. Efetov, {\it Phys. Rev. Lett.} {\bf 118}, 047001 (2017).

\bibitem{Nakamura2019} S. Nakamura, Y. Iida, Y. Murotani, R. Matsunaga, H. Terai, and R. Shimano, {\it Phys. Rev. Lett.} {\bf 122}, 257001 (2019).

\bibitem{Qi2013} X.-L. Qi, E. Witten, and S.-C. Zhang, {\it Phys. Rev. B} {\bf 87}, 134519 (2013).

\bibitem{Shyta2024} V. Shyta, J. van den Brink, and F. S. Nogueira, {\it Phys. Rev. Research} {\bf 6}, 013240 (2024).

\bibitem{ShytaPRB2025} V. Shyta, J. van den Brink, and F. S. Nogueira, {\it Phys. Rev. B} {\bf 112}, 104517 (2025).

\bibitem{Abyaneh20252} M. Z. Abyaneh, {\it Annals of Physics} {\bf 488}, 170412 (2026).


\bibitem{Gennes} P. G. de Gennes, ``Superconductivity of Metals and Alloys", Addison-Wesley (1989).

\bibitem{Bogoliubov1} N. N. Bogoliubov, {\it Sov. Phys. JETP} {\bf 7}, 41 (1958).

\bibitem{NJL1961a} Y. Nambu and G. Jona-Lasinio, {\it Phys. Rev.} {\bf 122}, 345 (1961).

\bibitem{NJL1961b} Y. Nambu and G. Jona-Lasinio, {\it Phys. Rev.} {\bf 124}, 246 (1961).

\bibitem{Hatsuda1994} T. Hatsuda and T. Kunihiro, {\it Phys. Rep.} {\bf 247}, 221 (1994).

\bibitem{Matsunaga2014} R. Matsunaga, N. Tsuji, H. Fujita, A. Sugioka, K. Makise, Y. Uzawa, H. Terai, Z. Wang, H. Aoki, and R. Shimano, {\it Science} {\bf 345}, 1145 (2014).


\bibitem{Fang2024} J. Fang, C. Zhang, H. Lin, and Z. Ma,
{\it Phys. Rev. B} {\bf 110}, 014515 (2024).

\bibitem{Silaev2018} M. Silaev, T. Winyard, and E. Babaev,
{\it Phys. Rev. B} {\bf 97}, 174504 (2018).

\bibitem{Speight2019} M. Speight, T. Winyard, and E. Babaev,
{\it Phys. Rev. B} {\bf 100}, 174514 (2019).

\bibitem{OBrien2017} T. E. O'Brien, C. W. J. Beenakker, and I. Adagideli, {\it Phys. Rev. Lett.} {\bf 118}, 207701 (2017).

\bibitem{Qi2016} Y. Qi {\it et al.}, {\it Nat. Commun.} {\bf 7}, 11038 (2016).

\bibitem{Jiang2017} J. Jiang {\it et al.}, {\it Nat. Commun.} {\bf 8}, 13973 (2017).

\bibitem{Sinha2020} D. Sinha, {\it Phys. Rev. B} {\bf 102}, 085144 (2020).
\bibitem{London1935} F. London and H. London, {\it Proc. R. Soc. A} {\bf 149}, 71 (1935).

\bibitem{Meissner} W. Meissner and R. Ochsenfeld, {\it Naturwissenschaften} {\bf 21}, 787 (1933).

\bibitem{Tinkham2004} M. Tinkham, ``Introduction to Superconductivity", 2nd ed. Dover (2004).

\bibitem{Abyaneh20251} M. Z-Abyaneh, M. Farhoudi, M. Mashkoori, {\it Sci. Rep.} {\bf 15}, 13803 (2025).

\bibitem{Silaev2012}
M. Silaev and E. Babaev,
{\it Phys. Rev. B} {\bf 85}, 134514 (2012).

\bibitem{Orlova2013}
N. V. Orlova, A. A. Shanenko,
M. V. Milo\v{s}evi\'c, F. M. Peeters,
A. V. Vagov, and V. M. Axt,
{\it Phys. Rev. B} {\bf 87}, 134510 (2013).

\bibitem{Vagov2012b}
A. Vagov, A. A. Shanenko,
M. V. Milo\v{s}evi\'c, V. M. Axt,
and F. M. Peeters,
{\it Phys. Rev. B} {\bf 86}, 144514 (2012).
\bibitem{Watanabe1985}
S. Watanabe and T. Usui,
{\it Prog. Theor. Phys.} {\bf 73}, 1305 (1985).

\bibitem{Hecker2018}
M. Hecker and J. Schmalian,
{\it npj Quantum Mater.} {\bf 3}, 26 (2018).

\bibitem{Hecker2023}
M. Hecker, R. Willa, J. Schmalian,
and R. M. Fernandes,
{\it Phys. Rev. B} {\bf 107}, 224503 (2023).

\bibitem{Liu2017}
T. Liu, M. Franz, and S. Fujimoto,
{\it Phys. Rev. B} {\bf 96}, 224518 (2017).

\bibitem{Sukhachov2019}
P. O. Sukhachov, E. V. Gorbar,
I. A. Shovkovy, and V. A. Miransky,
{\it J. Phys.: Condens. Matter}
{\bf 31}, 055602 (2019).
\bibitem{Mahan} G. D. Mahan, {\it Many-Particle Physics},
3rd ed. (Kluwer Academic/Plenum Publishers,
New York, 2000).


\end{thebibliography}
\end{document}